\documentclass[journal]{IEEEtran}
\usepackage{amsmath,amsfonts}
\usepackage{algorithmic}
\usepackage{algorithm}
\usepackage{array}
\usepackage[caption=false,font=footnotesize]{subfig}
\usepackage{textcomp}
\usepackage{stfloats}
\usepackage{url}
\usepackage{verbatim}
\usepackage{graphicx}
\usepackage{cite}
\usepackage{bm} 
\usepackage{amssymb}
\usepackage{booktabs}
\usepackage{etoolbox}
\AtBeginEnvironment{thebibliography}{%
  \let\originalbibemph\emph
  \renewcommand{\emph}[1]{%
    \ifstrequal{#1}{et~al.}{et~al.}{\originalbibemph{#1}}%
  }%
}

\usepackage[colorlinks=true,
            linkcolor=blue,
            citecolor=blue,
            urlcolor=blue]{hyperref}
\renewcommand{\eqref}[1]{\hyperref[#1]{\textup{(\ref*{#1})}}}
\makeatletter
\renewcommand{\@cite}[2]{%
  \textcolor{blue}{[}#1%
  \if@tempswa\textcolor{blue}{, #2}\fi%
  \textcolor{blue}{]}%
}
\makeatother

\begin{document}
\bstctlcite{IEEEexample:BSTcontrol}
\title{Low-Complexity Algorithms for Near-Field Localization: From Overlapping Subarrays to Spatial Wavelets}

\author{Wenjing~Lv,~\IEEEmembership{Member,~IEEE},
Xiaolong~Wu,
Xiyuan~Liu,~\IEEEmembership{Member,~IEEE},
Qingqing~Wu,~\IEEEmembership{Senior Member,~IEEE},
Rui~Wang,~\IEEEmembership{Senior Member,~IEEE},
Jun~Wu,~\IEEEmembership{Fellow,~IEEE},
and Bo~Huang,~\IEEEmembership{Member,~IEEE}%
\thanks{\textit{(Corresponding author: Xiyuan Liu.)} Wenjing~Lv, Xiaolong~Wu, and Bo~Huang are with the School of Electronic and Electrical Engineering, Shanghai University of Engineering Science, Shanghai 201620, China (e-mail: wenjinglv@sues.edu.cn; xiaolongwu@sues.edu.cn; huangbosues@sues.edu.cn). Xiyuan~Liu and Qingqing~Wu are with the School of Integrated Circuits, Shanghai Jiao Tong University, Shanghai 200240, China (e-mail: xiyuanliu\_sjtu@sjtu.edu.cn; qingqingwu@sjtu.edu.cn). Rui~Wang is with the College of Electronics and Information Engineering, Tongji University, Shanghai 201804, China, and also with the Shanghai Institute of Intelligent Science and Technology, Tongji University, Shanghai 201804, China (e-mail: ruiwang@tongji.edu.cn). Jun~Wu is with College of Computer Science and Artificial Intelligence, Fudan University, also with Institute of Trustworthy Embodied Artificial Intelligence, Fudan University, Shanghai 200438, China (e-mail: wujun@fudan.edu.cn).}%
}


\maketitle
\begin{abstract}
As wireless communication systems evolve toward higher carrier frequencies and larger array apertures, the near-field region expands significantly. In the near field, wavefront curvature makes the array response depend on both distance and angle.
Conventional subspace methods typically estimate these parameters jointly through a two-dimensional (2D) grid search.
However, the 2D grid search is computationally expensive, as are the construction and eigendecomposition of the full-array covariance matrix. To address these challenges, we first propose an overlapping-subarray processing (OSP) algorithm for near-field localization. The OSP algorithm enlarges local apertures by introducing overlap between adjacent subarrays. It estimates local multiple signal classification (MUSIC) spectra from lower-dimensional subarray observations and fuses them through geometric relationships to jointly estimate distance and angle. Considering spatially varying local approximation errors, we further propose a wavelet-based spatial processing (WSP) algorithm for near-field localization. The WSP forms local observations by applying Morlet-type spatial analysis functions to the full-array data. Numerical results show that the OSP algorithm improves localization accuracy over a non-overlapping subarray algorithm, while the WSP algorithm achieves higher accuracy than 2D-MUSIC. Complexity analysis shows that both algorithms have lower computational complexity than 2D-MUSIC.
\end{abstract}

\section{Introduction}
\IEEEPARstart{T}{o} meet the demand for higher data rates and greater system capacity in sixth-generation (6G) wireless networks, millimeter-wave (mmWave) and terahertz (THz) communications together with extra-large-scale multiple-input multiple-output (XL-MIMO) have attracted considerable attention~\cite{qiao2024sensing,cui2024wideband}.
The combination of high-frequency communications and large-aperture arrays requires near-field propagation to be considered in system modeling~\cite{tong2025beamforming,tang2025nonstationary}.
Several criteria have been proposed to distinguish the near field from the far field. Among them, the Rayleigh distance is widely used and is typically given by $2D^2/\lambda$, where $D$ is the physical aperture of the array and $\lambda$ is the carrier wavelength~\cite{wu2024circular}.
A larger array aperture and a shorter carrier wavelength correspond to a larger Rayleigh distance, so the user equipment (UE) may lie in the radiative near-field region of the array~\cite{zhang2024sparse}.
In the radiative near field, wavefront curvature cannot be neglected, so a spherical-wave model is needed to describe the array response. By contrast, a plane-wave approximation is sufficient in the far field~\cite{kosasih2024beamdepth}.
Therefore, under these propagation conditions, a localization model must consider the effects of both wavefront direction and curvature on the array response~\cite{hua2024nearfield3d,sun2026misspecification}.

Wavefront curvature in near-field propagation makes the array response dependent on both angle and distance, enabling localization through their joint estimation~\cite{yang2024bounds,lu2024localization}.
However, near-field localization with large-aperture arrays faces two challenges.
First, estimating angle and distance jointly can be computationally expensive. A two-dimensional (2D) grid search evaluates every candidate pair, and an iterative solver may take many steps to converge~\cite{ebadi2025mutual,teng2025multiuser}.
Second, for conventional full-array subspace-based estimation methods, increasing the number of antenna elements enlarges the covariance matrix, thereby increasing the computational complexity of covariance matrix construction and eigenvalue decomposition (EVD)~\cite{chen2025tpsc}.
Therefore, reducing the computational complexity of both joint parameter estimation and array signal processing is a key issue in near-field localization with large-aperture arrays~\cite{cheng2025coprime}.

The main conventional approaches for near-field localization include maximum-likelihood estimation, sparse reconstruction, Bayesian inference, and subspace methods.
Maximum-likelihood methods estimate the unknown location or related parameters by maximizing the likelihood of the observations under an assumed statistical model~\cite{yan2025rislocalization}.
Sparse reconstruction methods exploit signal sparsity in the distance--angle domain for joint angle and distance estimation~\cite{lu2023mixed}, whereas Bayesian methods combine observations with prior information to infer the unknown parameters from their posterior distributions~\cite{li2024variational}.
Among subspace methods, multiple signal classification (MUSIC) exploits the orthogonality between the array response and the noise subspace to construct a spatial spectrum, whose peaks indicate the UE locations.
Since the near-field array response depends on both angle and distance, conventional 2D-MUSIC requires a joint distance--angle spectral search, with computational complexity increasing with the number of search grid points~\cite{huang2025modifiedmusic}.
To reduce the search complexity, existing studies have developed reduced-dimensional searches and staged parameter estimation methods.
For example, reduced-dimension MUSIC exploits the structure of the steering vector under a specific uniform linear array model to replace the 2D search with a one-dimensional (1D) angle search and recover the corresponding distance~\cite{zhang2018rdmusic}.
Another two-stage approach uses neural networks to construct surrogate covariance matrices, estimates the angle using estimation of signal parameters via rotational invariance techniques (ESPRIT), and then performs a 1D MUSIC distance search with the estimated angle fixed~\cite{gast2026aisubspace}.
However, even with a simpler search, some subspace methods still rely on a full-array covariance matrix.
The computational complexity of covariance matrix construction and EVD continues to increase with the number of antenna elements.
This motivates further investigation of array signal processing methods that reduce the computational complexity of covariance matrix construction and subspace estimation in large-aperture arrays~\cite{zuo2019subspace}.

Among these approaches, array partitioning reduces the dimensions of the covariance matrices to lower the computational cost of constructing them and performing EVD~\cite{teng2025partitioning}.
Specifically, it divides the full array into non-overlapping subarrays and replaces the full-array covariance matrix with one smaller matrix per subarray. The orders of these matrices sum to the order of the original matrix. The costs of covariance matrix construction and EVD scale quadratically and cubically with matrix order, respectively. The combined cost across the smaller matrices is therefore lower for each operation.
When the UE lies in the far field of each subarray, the local angles of arrival can be estimated using a plane-wave model~\cite{chen2021hspm,chen2023hspmirs}.
The geometric relationships between these angles and the UE location enable near-field localization~\cite{sun2020overlapped}.
Prior work used these relationships to develop localization algorithms with computational complexity linear in the number of antenna elements and further improved localization accuracy through refinement with a spherical-wave model~\cite{yuan2025scalable}.
However, the boundaries of a non-overlapping partition limit the local aperture of each subarray. This constraint may affect local angle estimation accuracy and, in turn, localization accuracy.
Moreover, the subarray center is typically chosen as the phase reference. Since the local plane-wave approximation neglects wavefront curvature, the resulting phase error grows with distance from the center, leading to larger model mismatch errors at the subarray edges. The magnitude of these errors increases with the subarray size. These methods assign equal weights to all elements within each subarray, so the larger errors near the edges can reduce localization accuracy by degrading local angle estimation.

To address these issues, we propose two low-complexity methods for near-field localization. The overlapping-subarray processing (OSP) method uses overlap between adjacent subarrays to enlarge local apertures and thereby improve localization accuracy. The wavelet-based spatial processing (WSP) method extends OSP by applying spatial weights to the received array signals. Elements near the subarray edges have larger model mismatch errors. The spatial weights reduce the contribution of these elements.

The main contributions can be summarized as follows:
\begin{itemize}
\item We propose the OSP method for near-field localization. Based on the non-overlapping array-partitioning approach in~\cite{yuan2025scalable}, the proposed design introduces overlapping subarrays to exploit larger local apertures for improved local angle estimation. The relationship between the overlap ratio and the phase error of the local plane-wave approximation is further analyzed, providing a basis for balancing aperture expansion and approximation accuracy in subarray design.

\item To reduce the impact of local plane-wave approximation errors at subarray edges on localization accuracy, we further propose the WSP method. The proposed method constructs Morlet-type spatial analysis functions based on the local analysis principle of the wavelet transform to replace the rectangular window functions used in the OSP method. These functions form local observations through weighted combinations of the received array signals. The weight magnitudes decay smoothly with distance from each local center, reducing the influence of larger approximation errors near the subarray edges.

\item Numerical results show that the OSP algorithm improves localization accuracy over the non-overlapping subarray algorithm, while the WSP algorithm achieves higher accuracy than the 2D-MUSIC algorithm. Complexity analysis shows that both proposed algorithms have lower computational complexity than 2D-MUSIC.
\end{itemize}

The remainder of this paper is organized as follows. Section~\ref{sec:system_model} introduces the system model. Section~\ref{third} presents the OSP algorithm for near-field localization. Section~\ref{fouth} introduces the WSP algorithm for near-field localization. Section~\ref{subsec:complexity} analyzes the computational complexity of both algorithms. Section~\ref{sec:numerical_results} evaluates the localization performance of the proposed algorithms through numerical simulations. Finally, Section~\ref{sec:conclusion} concludes the paper.

\textit{Notation:}
Boldface lowercase and uppercase letters denote vectors and matrices,
respectively, while italic letters denote scalars and calligraphic
letters denote sets.
The superscripts $(\cdot)^*$, $(\cdot)^{\mathrm{T}}$,
$(\cdot)^{\mathrm{H}}$, and $(\cdot)^{-1}$ denote complex
conjugation, transpose, conjugate transpose, and matrix inverse,
respectively.
The symbols $\mathbb{R}$ and $\mathbb{C}$ denote the fields of real
and complex numbers, respectively, and $\boldsymbol{I}_n$ denotes
the $n \times n$ identity matrix.
The imaginary unit is denoted by $\jmath = \sqrt{-1}$.
The notation $\|\cdot\|_2$ denotes the Euclidean norm, and
$\mathbb{E}\{\cdot\}$ denotes statistical expectation.
For a scalar $a$, $|a|$ denotes its magnitude; for a set
$\mathcal{A}$, $|\mathcal{A}|$ denotes its cardinality.
The notation $[\boldsymbol{a}]_i$ denotes the $i$-th entry of
$\boldsymbol{a}$, and $[\boldsymbol{A}]_{i,j}$ denotes the
$(i,j)$-th entry of $\boldsymbol{A}$.
The notation $\mathcal{CN}(\boldsymbol{\mu},\boldsymbol{\Sigma})$
denotes a circularly symmetric complex Gaussian distribution
with mean $\boldsymbol{\mu}$ and covariance matrix
$\boldsymbol{\Sigma}$.
Finally, $\mathcal{O}(\cdot)$ denotes the asymptotic order of
a remainder term or computational complexity.
\begin{figure}[t]
    \centering
    \includegraphics[width=\columnwidth]{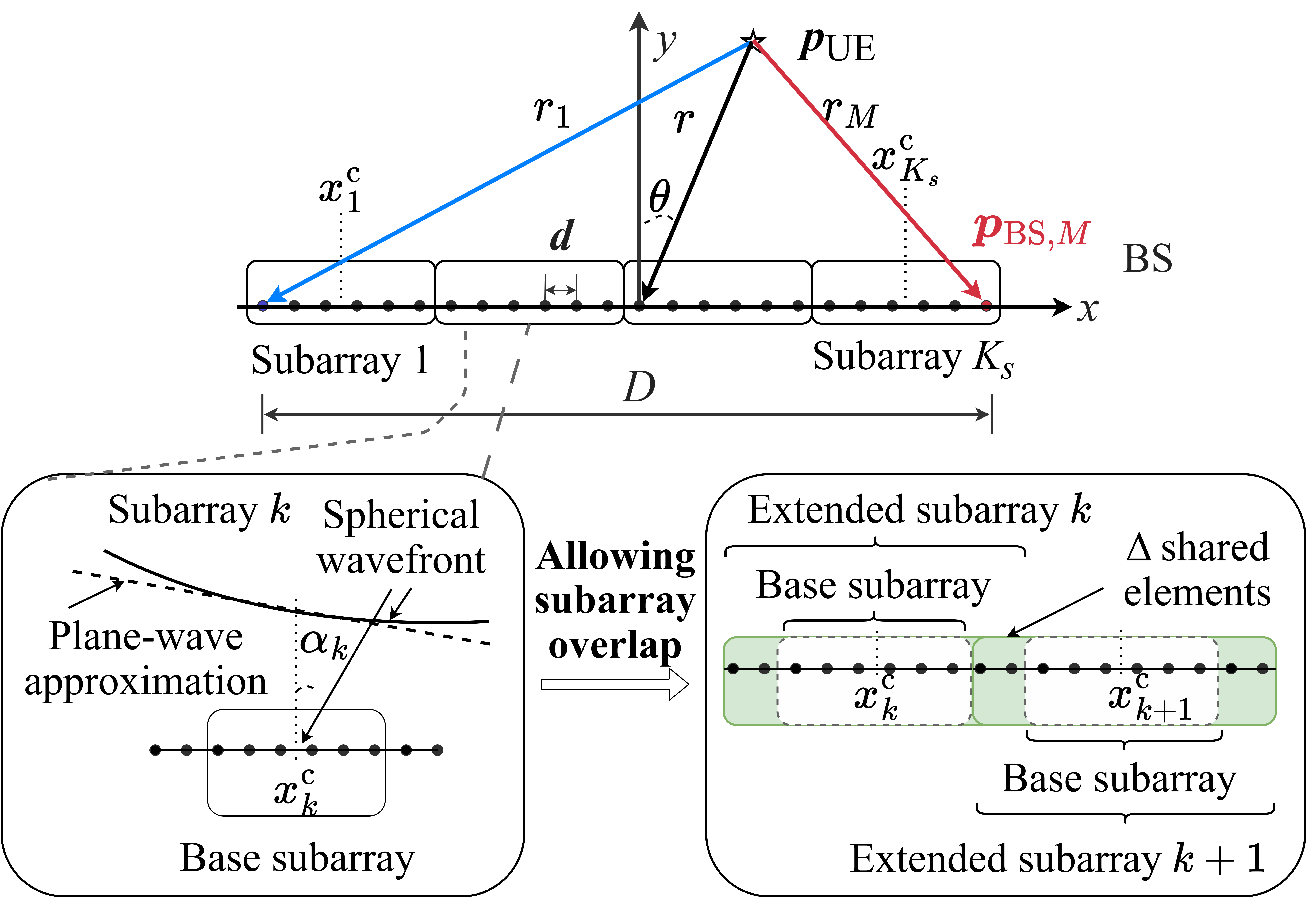}
    \caption{Near-field localization with overlapping ULA subarrays.}
    \label{fig:xitongmoxing}
\end{figure}
\section{System Model}
\label{sec:system_model}
As illustrated in Fig.~\ref{fig:xitongmoxing}, we consider a
narrowband uplink system with a base station (BS) equipped with an $M$-element
uniform linear array (ULA). The BS performs near-field localization of a single-antenna UE using the received uplink signals. The ULA is oriented along the $x$-axis and centered at the origin, with the positive $y$-axis taken as the angular reference direction. Let $d$ and $\lambda$ denote the inter-element spacing and carrier wavelength, respectively, with $d=\lambda/2$. The location of the $m$-th BS antenna element is given by
\begin{equation}
\boldsymbol{p}_{\mathrm{BS},m}
=
\left[
\left(m-\frac{M+1}{2}\right)d,\,
0
\right]^{\mathrm{T}},
\qquad
m=1,\ldots,M.
\end{equation}
For notational simplicity, we define the $x$-coordinate of the $m$-th element as $x_m=(m-(M+1)/2)d$, so that the array aperture is $D=(M-1)d$. Let $r$ and $\theta$ denote the distance and angle of the UE relative to the array center, respectively, where $\theta\in[-\pi/2,\pi/2]$ is measured from the positive $y$-axis. The UE location is given by $\boldsymbol{p}_{\mathrm{UE}}=[r\sin\theta,\,r\cos\theta]^{\mathrm{T}}$.

The uplink signal received by the BS is $\boldsymbol{y}_t=\boldsymbol{h}s_t+\boldsymbol{h}_{\mathrm{NLoS}}s_t+\boldsymbol{n}_t$, where $\boldsymbol{h}$ and $\boldsymbol{h}_{\mathrm{NLoS}}$ denote the line-of-sight (LoS) and the non-line-of-sight (NLoS) channel vectors, respectively, and $\boldsymbol{n}_t$ denotes receiver noise. At the mmWave and THz frequencies considered here, signal scattering is relatively weak. The received power of the NLoS components is much lower than that of the LoS component. Therefore, the NLoS contribution is included in the effective noise vector $\boldsymbol{z}_t\triangleq\boldsymbol{h}_{\mathrm{NLoS}}s_t+\boldsymbol{n}_t$. The UE is assumed to lie in the radiative near-field (Fresnel) region of the BS array. The distance $r$ between the UE and the array center satisfies $0.62\sqrt{D^{3}/\lambda} < r < L_{\mathrm{RD}}$, where $L_{\mathrm{RD}} = 2D^{2}/\lambda$ denotes the Rayleigh distance of the array~\cite{lu2024tutorial}. Fig.~\ref{fig:xitongmoxing} is not drawn to scale, with the array aperture $D$ exaggerated relative to the UE distance $r$. For an array whose aperture $D$ is much larger than the wavelength
$\lambda$, the radiative near-field lower bound $r>0.62D\sqrt{D/\lambda}$ implies that the distance $r$ from the UE to the array center is much larger than the array aperture $D$, i.e., $D/r\ll1$.

The signal received at the BS in the $t$-th snapshot can be written as
\begin{equation}
\boldsymbol{y}_t
=
\boldsymbol{h}
s_t
+
\boldsymbol{z}_t.
\end{equation}
Here, $\boldsymbol{h}=[h_1,\ldots,h_M]^{\mathrm{T}}
\in\mathbb{C}^{M}$ denotes the channel vector from the UE to the BS array. $s_t$ denotes the narrowband baseband signal transmitted by the UE during the $t$-th snapshot. The noise vector $\boldsymbol{z}_t$ follows a circularly
symmetric complex Gaussian distribution,
$\boldsymbol{z}_t\sim
\mathcal{CN}(\boldsymbol{0},\sigma_z^2\boldsymbol{I}_M)$,
where $\sigma_z^2$ is the noise variance.
The LoS channel coefficient between the UE and the $m$-th BS antenna element is given by
\begin{equation}
h_m
=
\beta_m
\exp\left(
-\jmath\frac{2\pi}{\lambda}r_m
\right),
\qquad
m=1,\ldots,M,
\end{equation}
where
$r_m=\left\|\boldsymbol{p}_{\mathrm{UE}}-\boldsymbol{p}_{\mathrm{BS},m}\right\|_2
=\sqrt{r^2+x_m^2-2rx_m\sin\theta}$
is the exact propagation distance from the UE to the $m$-th BS antenna element. The coefficient $\beta_m$ denotes the corresponding LoS amplitude gain. Under the free-space propagation model, assuming that all array elements have the same antenna gain, the channel amplitude gain is inversely proportional to the propagation distance. Therefore, taking the amplitude gain $\beta$ corresponding to the array center as the reference, we have
\begin{equation}
\frac{\beta_m}{\beta}=\frac{r}{r_m}.
\end{equation}
Since the distance from each array element to the array center does not exceed $D/2$, the triangle inequality yields
\begin{equation}
r-\frac{D}{2}\leq r_m\leq r+\frac{D}{2}.
\end{equation}
When $r>D/2$, we further obtain
\begin{equation}
\frac{1}{1+D/(2r)}
\leq \frac{\beta_m}{\beta}
\leq \frac{1}{1-D/(2r)}.
\end{equation}
Under the previously specified condition $D/r\ll1$,
both the lower and upper bounds on the above ratio
are close to $1$.
Since $|r_m-r|/r$ is small, we approximate $\beta_m$ by the amplitude gain $\beta$ at the array center. The same distance difference produces a phase shift of $-2\pi(r_m-r)/\lambda$ relative to the array center. This shift can be appreciable, so we retain $r_m$ in the phase term.
The LoS channel coefficient of the $m$-th BS antenna element can then be approximated as
$h_m\approx\beta\exp(-\jmath2\pi r_m/\lambda)$.
Accordingly, the resulting received signal model is
\begin{equation}
\boldsymbol{y}_t
= \beta
\left[
  e^{-\jmath 2\pi r_1/\lambda},\,\ldots,\,
  e^{-\jmath 2\pi r_M/\lambda}
\right]^{\mathrm{T}}
s_t + \boldsymbol{z}_t.
\end{equation}
By decomposing the propagation distance as $r_m=r+(r_m-r)$, we define the common complex gain as
$\bar{\beta}\triangleq\beta\exp(-\jmath2\pi r/\lambda)$.
Using the array center as the phase reference, the near-field steering vector associated with the UE location $(r,\theta)$ is defined as
\begin{equation}
\left[\boldsymbol{a}_{\mathrm{NF}}(r,\theta)\right]_m
=
\exp\!\left(
-\jmath\frac{2\pi}{\lambda}(r_m-r)
\right),
m=1,\ldots,M.
\end{equation}
Finally, defining the effective source signal as
$\tilde{s}_t\triangleq\bar{\beta}s_t$,
the near-field received-signal model used hereafter is given by
\begin{equation}
\boldsymbol{y}_t
=
\boldsymbol{a}_{\mathrm{NF}}(r,\theta)
\tilde{s}_t
+
\boldsymbol{z}_t.
\label{eq:received}
\end{equation}
For $T$ snapshots, the received vectors in \eqref{eq:received} are collected into
the full-array data matrix
\begin{equation}
\boldsymbol{Y}
\triangleq
\left[\boldsymbol{y}_{1},\ldots,\boldsymbol{y}_{T}\right] 
=
\boldsymbol{a}_{\mathrm{NF}}(r,\theta)
\tilde{\boldsymbol{s}}^{\mathrm{T}}
+\boldsymbol{Z},
\label{eq:full_array_data}
\end{equation}
where
$\tilde{\boldsymbol{s}}
\triangleq[\tilde{s}_{1},\ldots,\tilde{s}_{T}]^{\mathrm{T}}$
and
$\boldsymbol{Z}
\triangleq[\boldsymbol{z}_{1},\ldots,\boldsymbol{z}_{T}]$.

\section{OSP-Based Near-Field Localization}
\label{third}
\subsection{Subarray Partitioning and Local Plane-Wave Model}
\label{third-1}
To simplify near-field localization, prior work has partitioned a large-scale array into multiple subarrays such that a local plane-wave approximation can be used within each subarray, allowing the local received signals to be described using a plane-wave model~\cite{yuan2025scalable}. Following this approach, we partition the ULA
consisting of $M$ antenna elements into $K_s$ contiguous
and non-overlapping base subarrays.
The base subarray size $L_0=M/K_s$ is selected to ensure
that the UE lies in the far field of every base subarray,
with $K_s$ chosen to divide $M$.
The set of element indices for the $k$-th base subarray
is defined as
\begin{equation}
\mathcal{M}_k
=
\left\{
(k-1)L_0+1,\ldots,kL_0
\right\}.
\label{eq:m-index}
\end{equation}
For the $k$-th subarray, the index of its $\ell$-th element in the entire ULA is $m=(k-1)L_0+\ell$, where $\ell=1,\ldots,L_0$. Let $x_k^c=(x_{(k-1)L_0+1}+x_{kL_0})/2$ denote the center location of the $k$-th subarray, and define the local coordinate of the $m$-th element relative to the subarray center as $\xi_{k,\ell}=x_m-x_k^c$. Based on the geometry between the UE and the center of the $k$-th subarray, the distance from the UE to the subarray center is $r_k^c=\sqrt{(r\sin\theta-x_k^c)^2+r^2\cos^2\theta}$, and the corresponding local angle is defined as
\begin{equation}
\alpha_k
=
\arctan
\left(
\frac{r\sin\theta-x_k^c}
{r\cos\theta}
\right).
\label{eq:jiaodu}
\end{equation}
Here, $\alpha_k$ denotes the local angle of the UE relative to the center of the $k$-th subarray, measured with respect to the positive $y$-axis. For a subarray comprising $L_0$ elements, its aperture is $D_0=(L_0-1)d$. The UE lies in the far field of the $k$-th subarray when $r_k^c>2D_0^2/\lambda$. We refer to this inequality as the local far-field condition. With this choice of $L_0$, the UE lies in the far field of every base subarray while remaining in the near field of the full ULA.

For the $\ell$-th antenna element of the $k$-th subarray, its global and local coordinates satisfy $x_m=x_k^c+\xi_{k,\ell}$. With the subarray center as the reference, the exact propagation distance from the UE to this element can be expressed as
\begin{equation}
r_m
=
\sqrt{
(r_k^c)^2
+
\xi_{k,\ell}^2
-
2r_k^c\xi_{k,\ell}\sin\alpha_k
}.
\end{equation}
Taking the subarray center $\xi_{k,\ell}=0$ as the expansion point, a Taylor expansion of $r_m$ with respect to the local element coordinate $\xi_{k,\ell}$ yields
\begin{equation}
r_m
=
r_k^c
-
\xi_{k,\ell}\sin\alpha_k
+
\frac{\xi_{k,\ell}^2\cos^2\alpha_k}{2r_k^c}
+
\mathcal{O}
\left(
\frac{|\xi_{k,\ell}|^3}{(r_k^c)^2}
\right).
\label{eq:local_distance_taylor}
\end{equation}
The first-order term $-\xi_{k,\ell}\sin\alpha_k$ describes
the linear variation of the propagation distance with
the local element coordinate.
The second-order term captures the leading effect of
wavefront curvature omitted by the local plane-wave
approximation.
Its associated phase error provides a measure of model
mismatch, so we retain this term explicitly in the
expansion to analyze how increasing the subarray aperture
affects the approximation accuracy.
Under the local far-field condition defined above,
we retain only the constant and first-order distance
terms to obtain the local plane-wave approximation,
yielding
\begin{equation}
r_m
\approx
r_k^c
-
\xi_{k,\ell}\sin\alpha_k.
\label{eq:local_distance_approx}
\end{equation}
Although the UE is located in the near-field region of the entire ULA, the spherical wave can be approximated as a plane wave within a subarray satisfying the local far-field condition, and its phase varies linearly with the local element location.

Combining the near-field received-signal model in \eqref{eq:received} with the first-order propagation-distance approximation in \eqref{eq:local_distance_approx}, we have $r_m-r\approx(r_k^c-r)-\xi_{k,\ell}\sin\alpha_k$. Since $r_k^c-r$ is independent of the element location within the same subarray, its corresponding common phase term can be absorbed into the source signal. Define the local effective source signal of the $k$-th subarray as $\tilde{s}_{k,t}\triangleq\exp[-\jmath\frac{2\pi}{\lambda}(r_k^c-r)]\tilde{s}_t$. The received signal at the $\ell$-th element of the $k$-th subarray can then be approximated as
\begin{equation}
y_{m,t}
\approx
\exp\left(
\jmath\frac{2\pi}{\lambda}
\xi_{k,\ell}\sin\alpha_k
\right)
\tilde{s}_{k,t}
+
z_{m,t}.
\label{eq:local_element_received}
\end{equation}
Here, $z_{m,t}$ is the $m$-th element of the noise vector $\boldsymbol{z}_t$. Furthermore, for a local angle $\alpha$, the local plane-wave steering vector of the $k$-th subarray is defined as
\begin{equation}
\boldsymbol{a}_{\mathrm{FF},k}(\alpha)
=
\left[
  e^{\jmath 2\pi \xi_{k,1}\sin\alpha/\lambda},\,
  \ldots,\,
  e^{\jmath 2\pi \xi_{k,L_0}\sin\alpha/\lambda}
\right]^{\mathrm{T}}.
\label{eq:local_steering_vector}
\end{equation}
The corresponding local received-signal model can then be expressed as
\begin{equation}
\boldsymbol{y}_{k,t}
\approx
\boldsymbol{a}_{\mathrm{FF},k}(\alpha_k)
\tilde{s}_{k,t}
+
\boldsymbol{z}_{k,t}.
\label{eq:local_received_model}
\end{equation}
For $T$ snapshots, arranging the above received vectors into a data matrix yields
\begin{equation}
\boldsymbol{Y}_k
=
\left[
\boldsymbol{y}_{k,1},\ldots,\boldsymbol{y}_{k,T}
\right]\\
\approx
\boldsymbol{a}_{\mathrm{FF},k}(\alpha_k)
\tilde{\boldsymbol{s}}_k^{\mathrm{T}}
+
\boldsymbol{Z}_k,
\label{eq:local_data_matrix}
\end{equation}
where
$\tilde{\boldsymbol{s}}_k=
[\tilde{s}_{k,1},\ldots,\tilde{s}_{k,T}]^{\mathrm{T}}
$ is the local effective source-signal vector, and
$\boldsymbol{Z}_k=
[\boldsymbol{z}_{k,1},\ldots,\boldsymbol{z}_{k,T}]
$ is the noise matrix.
Here, $\boldsymbol{Y}_k$ consists of the $L_0$ rows of
$\boldsymbol{Y}$ in \eqref{eq:full_array_data} corresponding to the $k$-th base subarray, with all $T$ snapshots retained.
Therefore, under the local far-field condition, the original near-field spherical-wave received-signal model can be approximated within each subarray by a plane-wave received-signal model characterized by the local angle $\alpha_k$.
\subsection{Overlapping Subarray Design}
\label{third-2}
The above partition divides the ULA into base subarrays with smaller apertures, allowing the plane-wave approximation to be applied within each subarray when the local far-field condition is satisfied. With $M$ fixed, the non-overlapping partition in \eqref{eq:m-index} imposes a trade-off. Small apertures limit the accuracy of local far-field angle estimates. Larger apertures leave fewer subarrays, so localization relies on fewer angle estimates and may be less accurate. To utilize more elements while keeping the center location of each subarray unchanged, an overlapping-subarray design is introduced by extending the base subarrays. Specifically, each interior subarray, indexed by $k=2,\ldots,K_s-1$, is extended by $\Delta$ elements on each side, where $\Delta$ is an integer satisfying $0\leq\Delta\leq L_0$ and controls the extent of the subarray extension. When $\Delta=0$, the subarrays retain the initial non-overlapping partition defined in \eqref{eq:m-index}, with no shared antenna elements between adjacent subarrays. When $\Delta>0$, each interior subarray is symmetrically extended on both sides, thereby sharing a subset of elements with its adjacent subarrays. Owing to the boundaries at both ends of the ULA, the first and last subarrays remain unchanged. Let $\widetilde{\mathcal{M}}_k$ denote the element-index set of the extended $k$-th subarray. For the boundary subarrays, $\widetilde{\mathcal{M}}_k=\mathcal{M}_k$ for $k\in\{1,K_s\}$, whereas the interior subarrays have element-index sets $\widetilde{\mathcal{M}}_k=\left\{(k-1)L_0+1-\Delta,\ldots,kL_0+\Delta\right\}$ for $k=2,\ldots,K_s-1$, where $\mathcal{M}_k$ is defined in \eqref{eq:m-index}. The number of elements in the $k$-th overlapping subarray is
\begin{equation}
L_k
=
\left|\widetilde{\mathcal{M}}_k\right|
=
\begin{cases}
L_0, & k\in\{1,K_s\},\\
L_0+2\Delta, & 2\leq k\leq K_s-1.
\end{cases}
\label{eq:overlapping_subarray_size}
\end{equation}
Here, $\left|\widetilde{\mathcal{M}}_k\right|$ denotes the cardinality of $\widetilde{\mathcal{M}}_k$, i.e., the number of elements contained in the $k$-th overlapping subarray. Since each interior subarray is symmetrically extended on both sides of its original base subarray, its center remains at $x_k^c$. Therefore, as $\Delta$ increases, both the number of elements and the local array aperture of each interior subarray increase.

For any two adjacent interior subarrays, both subarrays are extended by $\Delta$ elements toward each other, resulting in $2\Delta$ shared elements. Moreover, each interior overlapping subarray contains $L_0+2\Delta$ elements. Accordingly, using the number of elements in an interior subarray as the normalization factor, the overlap ratio is defined as
\begin{equation}
\rho
=
\frac{2\Delta}{L_0+2\Delta}.
\label{eq:overlap_ratio}
\end{equation}
Because the first and last subarrays are not symmetrically extended owing to the ULA boundaries, their overlap structures with the adjacent interior subarrays differ from those between two interior subarrays. They are excluded from the definition of the common overlap ratio $\rho$. Consequently, $\rho$ characterizes the degree of overlap between adjacent interior subarrays and increases with the extension parameter $\Delta$.

The number of elements and the local aperture of each interior subarray increase as $\Delta$ grows, but so does the local plane-wave approximation error. According to the Taylor expansion in \eqref{eq:local_distance_taylor}, the leading term neglected by the first-order plane-wave approximation is the second-order distance term. For the $k$-th overlapping subarray, its local aperture is $D_k=(L_k-1)d$. Since each interior subarray is symmetric about its center $x_k^c$, the distance from the farthest element to the subarray center is $D_k/2$. The local plane-wave model retains only the constant and first-order terms in the propagation distance expansion. The magnitude of the phase error induced by the neglected second-order distance term is
\begin{equation}
\varepsilon_{\phi,k,\ell}
=
\frac{2\pi}{\lambda}
\frac{\xi_{k,\ell}^{2}\cos^{2}\alpha_k}{2r_k^c}
=
\frac{\pi\xi_{k,\ell}^{2}\cos^{2}\alpha_k}{\lambda r_k^c}.
\label{eq:element_phase_error}
\end{equation}
For a given UE location and subarray center, both $r_k^c$ and $\alpha_k$ are constant. Therefore, this error attains its maximum at the elements farthest from the subarray center. Since the elements at both ends of the subarray satisfy $|\xi_{k,\ell}|=D_k/2$, taking the maximum over all elements within the subarray yields
\begin{equation}
\delta_{\phi,k}
=
\max_{\ell=1,\ldots,L_k}\varepsilon_{\phi,k,\ell}
=
\frac{\pi D_k^2\cos^2\alpha_k}{4\lambda r_k^c}.
\label{eq:local_phase_error}
\end{equation}
When the effects of third- and higher-order distance terms are negligible, \eqref{eq:local_phase_error} can be used to approximately evaluate the maximum phase error associated with the plane-wave model mismatch of the subarray.
For interior overlapping subarrays, symmetric extension increases the aperture without changing the relative location between the subarray center and the UE. Therefore, $r_k^c$ and $\alpha_k$ remain unchanged as the extension parameter $\Delta$ varies. Substituting $D_k=(L_0+2\Delta-1)d$ into \eqref{eq:local_phase_error} yields
\begin{equation}
\delta_{\phi,k}
=
\frac{\pi (L_0+2\Delta-1)^2d^2\cos^2\alpha_k}
{4\lambda r_k^c}.
\label{eq:phase_error_extension}
\end{equation}
As shown in \eqref{eq:phase_error_extension}, increasing the extension parameter $\Delta$ provides more available array elements and enlarges the local aperture, while also increasing the phase error induced by the neglected second-order distance term. Therefore, overlapping extension requires a balance between the local aperture and the plane-wave approximation error. Once the overlapping subarrays are determined, the received data from each subarray can be used to estimate the local MUSIC spectrum.
\subsection{Local MUSIC Spectrum Estimation}
\label{third-3}
Once the overlapping subarrays are determined, the received data matrix $\boldsymbol{Y}_k$ in \eqref{eq:local_data_matrix} is updated according to the element-index set $\widetilde{\mathcal{M}}_k$, with dimensions $L_k\times T$. Correspondingly, the steering vector in \eqref{eq:local_steering_vector} is constructed using the local coordinates of the elements in the extended subarray and has dimension $L_k$. To estimate the local MUSIC spectrum, we  compute the sample covariance matrix of the $k$-th subarray as
\begin{equation}
\boldsymbol{R}_k
=
\frac{1}{T}\boldsymbol{Y}_k\boldsymbol{Y}_k^{\mathrm{H}}.
\label{eq:local_covariance}
\end{equation}
The EVD of the sample covariance matrix $\boldsymbol{R}_k$ of the $k$-th subarray is given by
\begin{equation}
\boldsymbol{R}_k
=
\boldsymbol{E}_{s,k}
\boldsymbol{\Lambda}_{s,k}
\boldsymbol{E}_{s,k}^{\mathrm{H}}
+
\boldsymbol{E}_{n,k}
\boldsymbol{\Lambda}_{n,k}
\boldsymbol{E}_{n,k}^{\mathrm{H}}.
\label{eq:local_evd}
\end{equation}
$\boldsymbol{E}_{s,k}$ and $\boldsymbol{E}_{n,k}$ denote the signal- and noise-subspace matrices of the $k$-th subarray, while $\boldsymbol{\Lambda}_{s,k}$ and $\boldsymbol{\Lambda}_{n,k}$ contain the corresponding signal and noise eigenvalues. For the single-UE model considered here, the signal subspace is formed by the eigenvector corresponding to the largest eigenvalue, whereas the noise subspace is formed by the remaining $L_k-1$ eigenvectors. MUSIC exploits the orthogonality between the true steering vector and the noise subspace under a matched model with spatially white noise uncorrelated with the signal. Here, the noise subspace is estimated from the sample covariance matrix. Therefore, the 1D local MUSIC spectrum of the $k$-th subarray is defined as
\begin{equation}
P_k(\alpha)
=
\frac{1}{
\boldsymbol{a}_{\mathrm{FF},k}^{\mathrm{H}}(\alpha)
\boldsymbol{E}_{n,k}
\boldsymbol{E}_{n,k}^{\mathrm{H}}
\boldsymbol{a}_{\mathrm{FF},k}(\alpha)
},
\qquad
\alpha\in\mathcal{G}_{\alpha}.
\label{eq:local_music_spectrum}
\end{equation}
Here, $\mathcal{G}_\alpha$ is the local angular search grid constructed by uniformly sampling $G_\alpha\geq2$ angles over the interval $[\alpha_{\min},\alpha_{\max}]$, i.e.,
$\mathcal{G}_\alpha=\left\{\alpha_{\min}+(g-1)(\alpha_{\max}-\alpha_{\min})/(G_\alpha-1)\right\}_{g=1}^{G_\alpha}$,
where $g$ is the grid-point index. The 1D local MUSIC spectrum is computed separately for each subarray over this grid, yielding $\{P_k(\alpha)\}_{k=1}^{K_s}$.
\subsection{Distance--Angle Spectrum Fusion}
\label{third-4}
The local MUSIC spectrum $P_k(\alpha)$ obtained above provides only information about the local angle of the UE relative to the center of the $k$-th subarray. An individual local MUSIC spectrum cannot directly determine the distance and global angle of the UE. Since the subarrays have different center locations $x_k^c$, the same candidate location corresponds to a set of different local angles relative to the respective subarray centers. For an arbitrary candidate location $(r,\theta)$, let $\alpha_k(r,\theta)$ denote its local angle relative to the center of the $k$-th subarray, calculated according to the same geometric relationship as that in \eqref{eq:jiaodu}. When the candidate location is close to the real UE location, its corresponding local angles simultaneously approach the peak locations of the respective local MUSIC spectra, and thus each subarray produces a large spectral response. Conversely, an incorrect candidate location generally cannot simultaneously match the peak locations of multiple local MUSIC spectra. The local MUSIC spectra of multiple subarrays can be combined to estimate the distance and angle of the UE.

Since the first and last subarrays retain their original numbers of elements, whereas the interior subarrays contain more elements after the overlapping extension, the local aperture and the number of elements involved in spectrum estimation vary across the subarrays. Consequently, the local MUSIC spectra may differ in magnitude. Each local MUSIC spectrum is normalized by its maximum value over the local angular search grid as
\begin{equation}
\bar{P}_k(\alpha)
=
\frac{P_k(\alpha)}
{\displaystyle
\max_{\alpha'\in\mathcal{G}_{\alpha}}P_k(\alpha')},
\qquad
k=1,\ldots,K_s.
\label{eq:normalized_local_spectrum}
\end{equation}
For an arbitrary candidate location $(r,\theta)$, the spectral value $\bar{P}_k\!\left(\alpha_k(r,\theta)\right)$ is retrieved from the $k$-th normalized local MUSIC spectrum using the corresponding local angle $\alpha_k(r,\theta)$. The logarithms of the local spectral values corresponding to the individual subarrays are then summed to construct the fused distance--angle spectrum
\begin{equation}
J(r,\theta)
=
\sum_{k=1}^{K_s}
\log\left[
\bar{P}_k\!\left(\alpha_k(r,\theta)\right)
\right].
\label{eq:2d_fused_spectrum}
\end{equation}
For a candidate location close to the real UE location, the corresponding local angles simultaneously approach the peak locations of the respective local MUSIC spectra. Large normalized spectral values are obtained across multiple subarrays, resulting in a large value of the fused spectrum $J(r,\theta)$.

The search grids $\mathcal{G}_r$ and $\mathcal{G}_\theta$ are constructed by uniformly selecting $G_r$ and $G_\theta$ grid points over the distance interval $[r_{\min},r_{\max}]$ and the global angular interval $[\theta_{\min},\theta_{\max}]$, respectively. For each candidate location $(r,\theta)\in\mathcal{G}_r\times\mathcal{G}_\theta$, the fused spectrum value in \eqref{eq:2d_fused_spectrum} is computed. The candidate location corresponding to the maximum spectral value over the grid is selected as the final distance and angle estimates of the UE, i.e.,
\begin{equation}
(\hat{r},\hat{\theta})
=
\underset{
\substack{
r\in\mathcal{G}_r,\theta\in\mathcal{G}_{\theta}
}
}{
\arg\max
}
J(r,\theta).
\label{eq:range_angle_estimation}
\end{equation}
The local MUSIC spectra obtained from multiple subarrays are combined through the local angles corresponding to each candidate location, thereby enabling joint distance and angle estimation of the UE. The main steps of the OSP algorithm are summarized in Algorithm~\ref{alg:osp}.

\begin{algorithm}[!t]
\caption{OSP Algorithm}
\label{alg:osp}
\renewcommand{\algorithmicrequire}{\textbf{Input:}}
\renewcommand{\algorithmicensure}{\textbf{Output:}}
\begin{algorithmic}[1]
\REQUIRE Received data $\boldsymbol{Y}$, array locations $\{x_m\}$, wavelength $\lambda$, parameters $K_s$ and $\Delta$, and search grids $\mathcal{G}_{\alpha}$, $\mathcal{G}_r$, and $\mathcal{G}_{\theta}$.
\ENSURE Estimated UE location $(\hat{r},\hat{\theta})$.
\STATE Partition the ULA into $K_s$ base subarrays with $L_0=M/K_s$ and determine their centers $x_k^c$.
\STATE Extend each interior subarray by $\Delta$ elements on each side to obtain $\widetilde{\mathcal{M}}_k$, while keeping the boundary subarrays unchanged.
\FOR{$k=1,\ldots,K_s$}
    \STATE Select $\boldsymbol{Y}_k$ from $\boldsymbol{Y}$ according to $\widetilde{\mathcal{M}}_k$.
    \STATE Compute $\boldsymbol{R}_k=\boldsymbol{Y}_k\boldsymbol{Y}_k^{\mathrm{H}}/T$.
    \STATE Obtain $\boldsymbol{E}_{n,k}$ from the eigenvectors of $\boldsymbol{R}_k$ corresponding to the $L_k-1$ smallest eigenvalues.
    \STATE Compute and normalize $P_k(\alpha)$ over $\mathcal{G}_{\alpha}$ using \eqref{eq:local_music_spectrum} and \eqref{eq:normalized_local_spectrum}.
\ENDFOR
\STATE Calculate $\alpha_k(r,\theta)$ for all $k$ over $\mathcal{G}_r\times\mathcal{G}_{\theta}$ using \eqref{eq:jiaodu}.
\STATE Compute $J(r,\theta)$ using \eqref{eq:2d_fused_spectrum} and find its maximum to estimate $(\hat{r},\hat{\theta})$.
\end{algorithmic}
\end{algorithm}
\section{WSP-Based Near-Field Localization}
\label{fouth}
As mentioned above, the OSP method uses overlapping subarrays to enlarge the local aperture, but a larger subarray aperture increases the mismatch between the local plane-wave model and the spherical-wave response at the subarray edges. Inspired by the wavelet transform, we propose the WSP method as an extension of this approach, replacing the rectangular window with a spatial wavelet window whose magnitude decreases with distance from the local center.
\subsection{Wavelet-Based Local Array Processing}
\label{fouth-1}
\begin{figure}[!t]
    \centering
    \subfloat[Rectangular window]{%
        \includegraphics[width=\columnwidth]
        {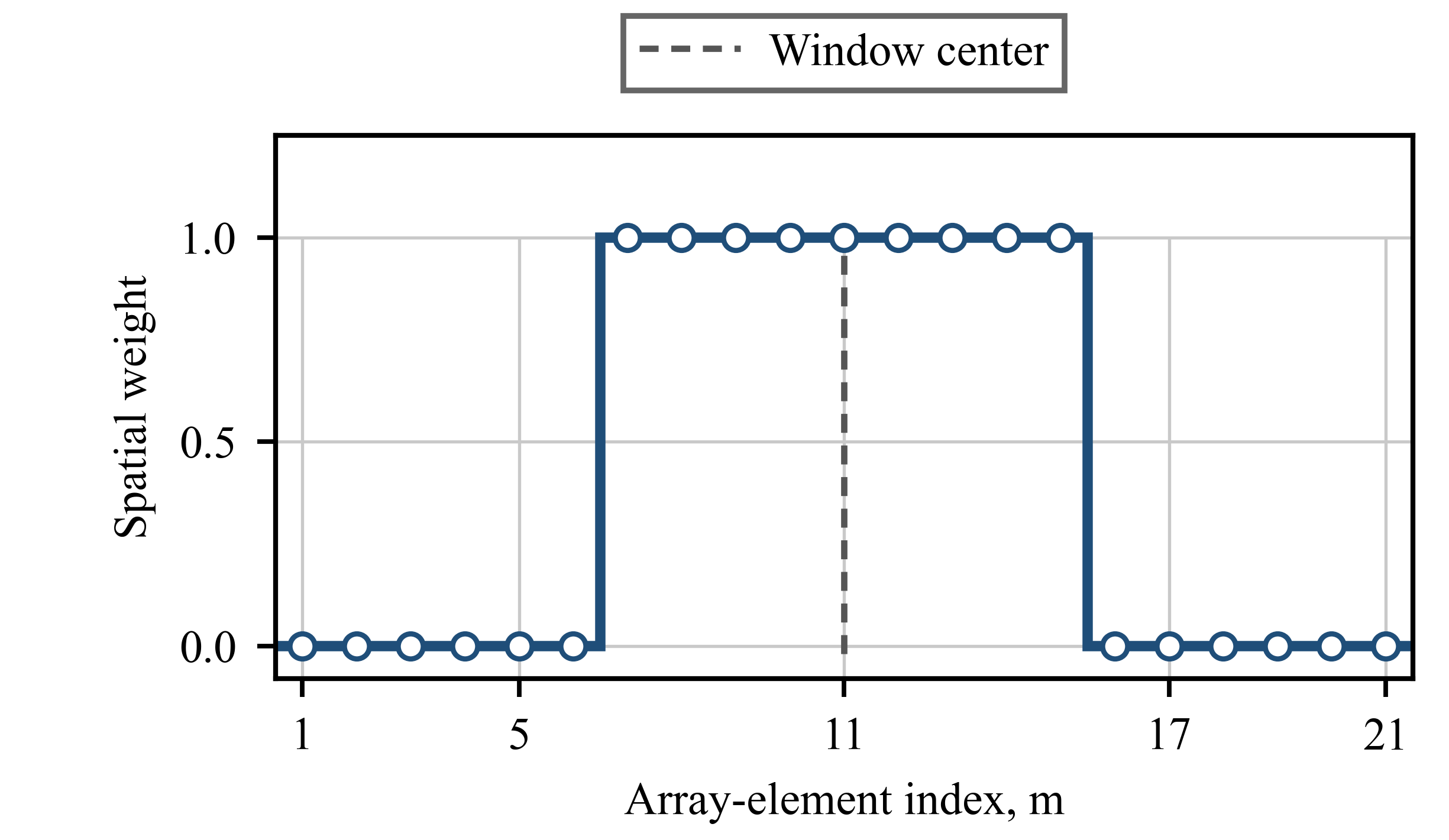}%
    }

    \par\medskip

    \subfloat[Spatial wavelet window]{%
        \includegraphics[width=\columnwidth]
        {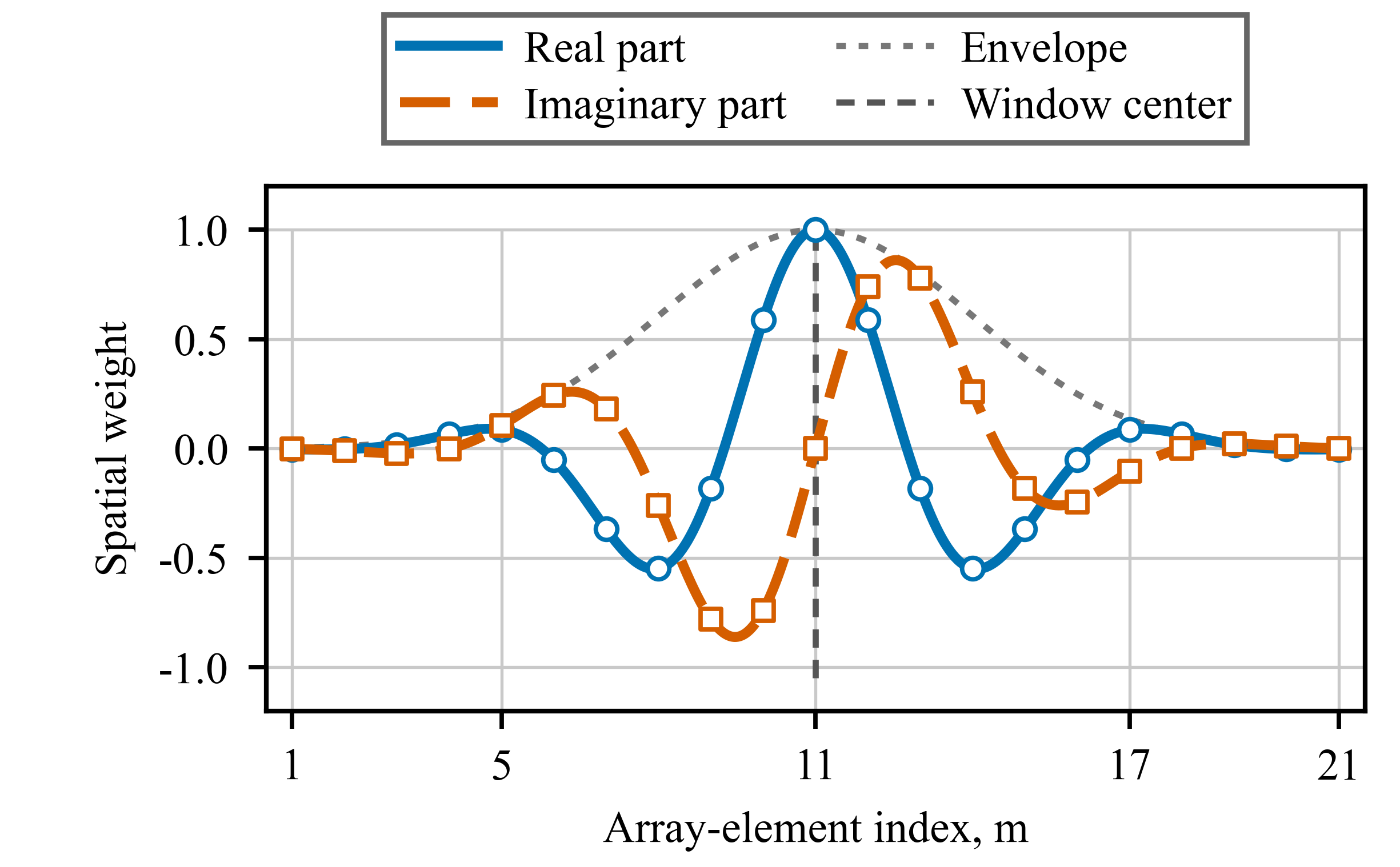}%
    }
    \caption{Comparison of array element weights for the two windows.}
    \label{fig:windows}
\end{figure}

As indicated by \eqref{eq:phase_error_extension}, the effective spatial extent must be properly controlled in local array processing. Enlarging the local aperture allows more array elements to be utilized and can improve local angle estimation, but it also increases the plane-wave approximation error. Specifically, expanding an interior subarray symmetrically from $L_0$ to $L_0+2\Delta$ elements increases the maximum second-order phase error by a factor of $\big[(L_0+2\Delta-1)/(L_0-1)\big]^2$ for a fixed UE location and an unchanged subarray center. In this design, each local observation is formed from a set of contiguous array elements. From the perspective of spatial weighting, the element-selection process can be described by a spatial window function $\chi_k(x_m)$ defined over the full array. Subarray selection according to the element-index set $\widetilde{\mathcal M}_k$ corresponds to a rectangular window
\begin{equation}
\chi_k(x_m)=
\begin{cases}
1, & |x_m-x_k^c|\leq D_k/2,\\
0, & \text{otherwise}.
\end{cases}
\label{eq:rectangular_window}
\end{equation}
As shown in Fig.~\hyperref[fig:windows]{\ref*{fig:windows}(a)}, the rectangular window assigns unit weight to all elements within the subarray, including those near its edges, and zero weight to elements outside it. The second-order phase error of the local plane-wave approximation increases with distance from the subarray center.
To reduce the contribution of elements with larger phase errors, we use spatial analysis functions whose magnitudes decrease with distance from the local center $x_k^c$ shown in Fig.~\ref{fig:xitongmoxing}. Each local observation for the $k$-th region is a weighted sum of the signals received across the full array, with coefficients obtained from these functions.

To implement the above spatial weighting, the Morlet mother wavelet is adopted as the basic analysis function. Following the standard form of the wavelet transform in~\cite{Rioul1991Wavelets}, spatial analysis functions are constructed for the signals received at the array to form locally weighted combinations of observations from different array elements, thereby extracting angular information from each local region.
Specifically, for the $k$-th local center $x_k^c$, $B$ analysis angles $\{\alpha_q\}_{q=1}^{B}$ are selected. To match the phase variation of the local plane wave in \eqref{eq:local_steering_vector}, the spatial wavenumber corresponding to the analysis angle $\alpha_q$ is set to
\begin{equation}
\kappa_q=\frac{2\pi}{\lambda}\sin\alpha_q,
\qquad q=1,\ldots,B.
\label{eq:wavelet_wavenumber}
\end{equation} The spatial analysis function is then given by
\begin{equation}
\widetilde{\psi}_{k,q}(x_m)
=
\exp\!\left[-\frac{(x_m-x_k^c)^2}{2\sigma_x^2}\right]
\exp\!\left[\jmath\kappa_q(x_m-x_k^c)\right],
\label{eq:spatial_morlet_unnormalized}
\end{equation}
where $\sigma_x$ controls the spatial width of the Gaussian envelope, assigning larger weights to elements near the local center and progressively smaller weights to elements farther away.
According to \eqref{eq:element_phase_error}, the phase error of the local plane-wave approximation increases quadratically with the distance from an element to the center. Therefore, $\sigma_x$ should be appropriately selected to keep the phase error sufficiently small over the region containing the dominant weights.
The values of each spatial analysis function at all $M$ element locations are further normalized as
\begin{equation}
\psi_{k,q}(x_m)
=
\frac{\widetilde{\psi}_{k,q}(x_m)}
{\left(
\sum_{i=1}^{M}
\left|\widetilde{\psi}_{k,q}(x_i)\right|^2
\right)^{1/2}},
\label{eq:spatial_morlet_wavelet}
\end{equation}
such that $\sum_{m=1}^{M}|\psi_{k,q}(x_m)|^2=1$.
The weight magnitudes of this function decay smoothly with the distance from each element to the local center, and the corresponding spatial weighting is illustrated in Fig.~\hyperref[fig:windows]{\ref*{fig:windows}(b)}.

For the $k$-th local center, the values of the normalized Morlet-type spatial analysis function defined in \eqref{eq:spatial_morlet_wavelet} at all element locations are collected into the $q$-th spatial wavelet vector
\begin{equation}
\boldsymbol{w}_{k,q}
=
\left[
\psi_{k,q}(x_1),
\ldots,
\psi_{k,q}(x_M)
\right]^{\mathrm{T}}.
\label{eq:wavelet_vector}
\end{equation}
The spatial wavelet vectors corresponding to the $B$ analysis angles are then combined to form the wavelet transform matrix associated with the $k$-th local center as
\begin{equation}
\boldsymbol{W}_k
=
\left[
  \boldsymbol{w}_{k,1},\,\ldots,\,\boldsymbol{w}_{k,B}
\right]^{\mathrm{H}}
\in \mathbb{C}^{B\times M}.
\label{eq:wavelet_matrix}
\end{equation}
Applying the wavelet transform matrix $\boldsymbol{W}_k$ associated
with the $k$-th local center to the full-array received data matrix
$\boldsymbol{Y}$ in \eqref{eq:full_array_data} yields the
wavelet-domain observation matrix
\begin{equation}
\widetilde{\boldsymbol{Y}}_k
\triangleq \boldsymbol{W}_k\boldsymbol{Y}
=
\boldsymbol{W}_k\boldsymbol{a}_{\mathrm{NF}}(r,\theta)
\tilde{\boldsymbol{s}}^{\mathrm{T}}
+
\widetilde{\boldsymbol{Z}}_k,
\label{eq:wavelet_received_model}
\end{equation}
where
$\widetilde{\boldsymbol{Z}}_k
\triangleq \boldsymbol{W}_k\boldsymbol{Z}$
is the wavelet-domain noise matrix, and
$\widetilde{\boldsymbol{Y}}_k,
\widetilde{\boldsymbol{Z}}_k
\in \mathbb{C}^{B\times T}$.
Since the wavelet transform operates along the spatial dimension
of the array, the observation matrices associated with different
local centers share the same effective source-signal vector
$\tilde{\boldsymbol{s}}$. Meanwhile, the spatial weights in $\boldsymbol{W}_k$ vary with the local center $x_k^c$.
Consequently, although these observation matrices are formed from
the same full-array received data, they capture angular information
associated with different local regions. 
\subsection{Noise Whitening}
\label{fouth-2}
According to \eqref{eq:wavelet_received_model}, the wavelet-domain
noise matrix associated with the $k$-th local center is
$\widetilde{\boldsymbol{Z}}_k=\boldsymbol{W}_k\boldsymbol{Z}$.
At each snapshot, the wavelet transform forms multiple noise components by applying different spatial weights to the same set of antenna noise samples. The resulting wavelet-domain noise components can be correlated even when the original noise samples are independent across antennas. Let $\widetilde{\boldsymbol{z}}_{k,t}$ denote the
$t$-th column of $\widetilde{\boldsymbol{Z}}_k$. Its $q$-th
component is
\begin{equation}
\widetilde{z}_{k,q,t}
=
\boldsymbol{w}_{k,q}^{\mathrm{H}}\boldsymbol{z}_t.
\label{eq:wavelet_noise_component}
\end{equation}
For $q_1\neq q_2$, the cross-correlation between the corresponding
noise components is
\begin{equation}
\mathbb{E}\!\left[
\widetilde{z}_{k,q_1,t}
\widetilde{z}_{k,q_2,t}^{*}
\right]
=
\sigma_z^2
\boldsymbol{w}_{k,q_1}^{\mathrm{H}}
\boldsymbol{w}_{k,q_2}.
\label{eq:wavelet_noise_cross_correlation}
\end{equation}
The normalization in \eqref{eq:spatial_morlet_wavelet} ensures that
each spatial wavelet vector has unit norm, but does not ensure mutual
orthogonality. Consequently, the wavelet-domain noise components
are generally correlated, with covariance matrix
\begin{equation}
\widetilde{\boldsymbol{R}}_{z,k}
\triangleq
\frac{1}{T}\mathbb{E}\!\left[
\widetilde{\boldsymbol{Z}}_k
\widetilde{\boldsymbol{Z}}_k^{\mathrm{H}}
\right]\\
=
\sigma_z^2\boldsymbol{W}_k\boldsymbol{W}_k^{\mathrm{H}}.
\label{eq:wavelet_noise_covariance}
\end{equation}
In general,
$\boldsymbol{W}_k\boldsymbol{W}_k^{\mathrm{H}}
\neq\boldsymbol{I}_{B}$,
so the transformed noise is colored.

From \eqref{eq:wavelet_received_model}, the covariance matrix of
the wavelet-domain observations can be expressed as
\begin{multline}
\hfill
\widetilde{\boldsymbol{R}}_k
\triangleq \frac{1}{T}\mathbb{E}\!\left[
  \widetilde{\boldsymbol{Y}}_k
  \widetilde{\boldsymbol{Y}}_k^{\mathrm{H}}
\right]
\hfill\hspace{\multlinegap} \\
= \frac{\mathbb{E}\!\left[
  \tilde{\boldsymbol{s}}^{\mathrm{H}}\tilde{\boldsymbol{s}}
\right]}{T}
\boldsymbol{W}_k\boldsymbol{a}_{\mathrm{NF}}(r,\theta)
\boldsymbol{a}_{\mathrm{NF}}^{\mathrm{H}}(r,\theta)
\boldsymbol{W}_k^{\mathrm{H}}
+ \sigma_z^2\boldsymbol{W}_k\boldsymbol{W}_k^{\mathrm{H}}.
\label{eq:wavelet_observation_covariance}
\end{multline}
Consider any nonzero vector $\boldsymbol{u}$ orthogonal
to the wavelet-domain signal response, such that
\begin{equation}
\left[
\boldsymbol{W}_k\boldsymbol{a}_{\mathrm{NF}}(r,\theta)
\right]^{\mathrm{H}}\boldsymbol{u}=0.
\label{eq:wavelet_signal_orthogonality}
\end{equation}
Right-multiplying \eqref{eq:wavelet_observation_covariance} by
$\boldsymbol{u}$ and using \eqref{eq:wavelet_signal_orthogonality} eliminates the signal term,
yielding
\begin{equation}
\widetilde{\boldsymbol{R}}_k\boldsymbol{u}
=
\sigma_z^2
\boldsymbol{W}_k\boldsymbol{W}_k^{\mathrm{H}}\boldsymbol{u}.
\label{eq:wavelet_covariance_action}
\end{equation}
If
$\boldsymbol{W}_k\boldsymbol{W}_k^{\mathrm{H}}
=\boldsymbol{I}_{B}$,
this reduces to
$\widetilde{\boldsymbol{R}}_k\boldsymbol{u}
=\sigma_z^2\boldsymbol{u}$.
Thus, nonzero vectors orthogonal to the signal response are
eigenvectors associated with the noise eigenvalue $\sigma_z^2$,
as required by standard MUSIC.
However, the wavelet-domain noise generally does not satisfy this white-noise condition. Even if $\boldsymbol{u}$ is orthogonal
to the signal response, it is possible that
\begin{equation}
\left[
\boldsymbol{W}_k
\boldsymbol{a}_{\mathrm{NF}}(r,\theta)
\right]^{\mathrm{H}}
\boldsymbol{W}_k\boldsymbol{W}_k^{\mathrm{H}}\boldsymbol{u}
\neq 0.
\label{eq:wavelet_colored_noise_coupling}
\end{equation}
Therefore, directly selecting the eigenvectors associated with
the smaller eigenvalues of $\widetilde{\boldsymbol{R}}_k$ does not
guarantee a noise subspace orthogonal to the signal response.

To eliminate the noise correlation introduced by the
wavelet transform, we whiten the noise using a Cholesky
decomposition~\cite{yue2024hybrid}. According to \eqref{eq:wavelet_noise_covariance}, the correlation structure of the wavelet-domain noise is determined by $\boldsymbol{W}_k\boldsymbol{W}_k^{\mathrm{H}}$. When $\boldsymbol{W}_k$ has full row rank, $\boldsymbol{W}_k\boldsymbol{W}_k^{\mathrm{H}}$ is Hermitian positive definite and thus admits the Cholesky decomposition
\begin{equation}
\boldsymbol{W}_k\boldsymbol{W}_k^{\mathrm{H}}
=
\boldsymbol{C}_k\boldsymbol{C}_k^{\mathrm{H}},
\label{eq:cholesky_decomposition}
\end{equation}
where $\boldsymbol{C}_k$ is a nonsingular lower-triangular matrix. Based on this decomposition, the whitening matrix associated with the $k$-th local center is constructed as
\begin{equation}
\boldsymbol{Q}_k
=
\boldsymbol{C}_k^{-1}.
\label{eq:whitening_matrix}
\end{equation}
Applying the whitening matrix $\boldsymbol{Q}_k$ to the wavelet-domain observation matrix $\widetilde{\boldsymbol{Y}}_k$ corresponding to the $k$-th local center yields the whitened observation matrix
\begin{equation}
\boldsymbol{Y}_k^{\mathrm{w}}
\triangleq
\boldsymbol{Q}_k\widetilde{\boldsymbol{Y}}_k.
\label{eq:whitened_observation}
\end{equation}
Using the wavelet-domain received-signal model in \eqref{eq:wavelet_received_model}, the whitened received-signal model can be written as
\begin{equation}
\boldsymbol{Y}_k^{\mathrm{w}}
=
\boldsymbol{Q}_k\boldsymbol{W}_k
\boldsymbol{a}_{\mathrm{NF}}(r,\theta)
\tilde{\boldsymbol{s}}^{\mathrm{T}}
+
\boldsymbol{Z}_k^{\mathrm{w}},
\label{eq:whitened_received_model}
\end{equation}
where
$\boldsymbol{Z}_k^{\mathrm{w}}
\triangleq
\boldsymbol{Q}_k\widetilde{\boldsymbol{Z}}_k
=
\boldsymbol{Q}_k\boldsymbol{W}_k\boldsymbol{Z}$
is the whitened noise matrix.
From the original array noise model
$\mathbb{E}[\boldsymbol{z}_t\boldsymbol{z}_t^{\mathrm{H}}]
=\sigma_z^2\boldsymbol{I}_M$
and
$\boldsymbol{Z}=[\boldsymbol{z}_1,\ldots,\boldsymbol{z}_T]$,
it follows that
$T^{-1}\mathbb{E}[\boldsymbol{Z}\boldsymbol{Z}^{\mathrm{H}}]
=\sigma_z^2\boldsymbol{I}_M$.
Using the Cholesky decomposition and the definition of the whitening matrix, the whitened noise covariance matrix is further obtained as
\begin{equation}
\begin{aligned}
\boldsymbol{R}_{z,k}^{\mathrm{w}}
&\triangleq
\frac{1}{T}\mathbb{E}\!\left[
\boldsymbol{Z}_k^{\mathrm{w}}
\bigl(\boldsymbol{Z}_k^{\mathrm{w}}\bigr)^{\mathrm{H}}
\right]\\
&=
\boldsymbol{Q}_k\boldsymbol{W}_k
\left(
\frac{1}{T}\mathbb{E}\!\left[
\boldsymbol{Z}\boldsymbol{Z}^{\mathrm{H}}
\right]
\right)
\boldsymbol{W}_k^{\mathrm{H}}\boldsymbol{Q}_k^{\mathrm{H}}\\
&=
\sigma_z^2\boldsymbol{Q}_k
\boldsymbol{W}_k\boldsymbol{W}_k^{\mathrm{H}}
\boldsymbol{Q}_k^{\mathrm{H}}
=
\sigma_z^2\boldsymbol{I}_{B}.
\end{aligned}
\label{eq:whitened_noise_covariance}
\end{equation}
Therefore, Cholesky whitening eliminates correlations among the wavelet-domain noise components and ensures that all components have the same noise power, thereby restoring the spatially white noise condition required by standard MUSIC.
\subsection{Wavelet-Domain MUSIC Spectrum Estimation}
\label{fouth-3}
After the wavelet transform and noise whitening, the data matrix corresponding to the $k$-th local center is given by \eqref{eq:whitened_observation}. To construct the local MUSIC spectrum, we extend the local plane-wave steering vector in \eqref{eq:local_steering_vector} to all $M$ array elements so that it is compatible with the wavelet transform matrix $\boldsymbol{W}_k$. The steering vector corresponding to a candidate angle $\alpha$ is defined as
\begin{equation}
\left[\boldsymbol{a}_{\mathrm{loc},k}(\alpha)\right]_m
=
\exp\!\left(
  \jmath\frac{2\pi}{\lambda}(x_m-x_k^c)\sin\alpha
\right),
\label{eq:wavelet_local_steering}
\end{equation}
where $x_m-x_k^c$ denotes the location of the $m$-th array element relative to the local center $x_k^c$, and $\alpha$ is a candidate angle in the local angular search grid.
MUSIC estimates angles by exploiting the orthogonality between the steering vector and the noise subspace. Since the noise subspace is estimated from the whitened wavelet-domain data, the steering vector used for the orthogonality test must undergo the same wavelet transform and whitening. Therefore, the effective steering vector is defined as
\begin{equation}
\boldsymbol{b}_k(\alpha)
=
\boldsymbol{Q}_k\boldsymbol{W}_k
\boldsymbol{a}_{\mathrm{loc},k}(\alpha).
\label{eq:wavelet_effective_steering}
\end{equation}
The sample covariance matrix is computed from the whitened data matrix $\boldsymbol{Y}_k^{\mathrm{w}}$ as
\begin{equation}
\boldsymbol{R}_k^{\mathrm{w}}
=
\frac{1}{T}
\boldsymbol{Y}_k^{\mathrm{w}}
\bigl(\boldsymbol{Y}_k^{\mathrm{w}}\bigr)^{\mathrm{H}}.
\label{eq:wavelet_covariance}
\end{equation}
EVD of $\boldsymbol{R}_k^{\mathrm{w}}$ yields an estimate of the noise subspace, denoted by $\boldsymbol{E}_{n,k}^{\mathrm{w}}$.
Using the effective steering vector $\boldsymbol{b}_k(\alpha)$, the 1D wavelet-domain MUSIC spectrum for the $k$-th local center is defined as
\begin{equation}
P_k^{\mathrm{w}}(\alpha)
=
\frac{1}{
\boldsymbol{b}_k^{\mathrm{H}}(\alpha)
\boldsymbol{E}_{n,k}^{\mathrm{w}}
\bigl(\boldsymbol{E}_{n,k}^{\mathrm{w}}\bigr)^{\mathrm{H}}
\boldsymbol{b}_k(\alpha)
}.
\label{eq:wavelet_music_spectrum}
\end{equation}
Evaluating this spectrum at each point on the local angular search grid and repeating the above procedure for all local centers yields the wavelet-domain MUSIC spectra $\{P_k^{\mathrm{w}}(\alpha)\}_{k=1}^{K_s}$.

After the wavelet-domain MUSIC spectrum is obtained at each local center,
2D localization is performed by replacing the local spectra in
\eqref{eq:normalized_local_spectrum} with the wavelet-domain spectra and applying the peak-search rule in \eqref{eq:range_angle_estimation}. For an arbitrary candidate location $(r,\theta)$, the corresponding local angle $\alpha_k(r,\theta)$ is first calculated based on the geometric relationship between the candidate location and the $k$-th local center $x_k^c$. The corresponding spectral value is then obtained from the $k$-th wavelet-domain MUSIC spectrum $P_k^{\mathrm{w}}$. The spectral value from each local center is divided by the maximum of its local spectrum over the local angular search grid. The resulting normalized values are then combined using the logarithmic fusion rule to obtain the fused spectrum at the candidate location. Finally, the UE distance and angle estimates $(\hat{r},\hat{\theta})$ are determined by searching for the peak of the fused spectrum.
The WSP algorithm is summarized in Algorithm~\ref{alg:wsp}.

\begin{algorithm}[!t]
\caption{WSP Algorithm}
\label{alg:wsp}
\renewcommand{\algorithmicrequire}{\textbf{Input:}}
\renewcommand{\algorithmicensure}{\textbf{Output:}}
\begin{algorithmic}[1]
\REQUIRE Received data $\boldsymbol{Y}$, array locations $\{x_m\}$, wavelength $\lambda$, local centers $\{x_k^c\}$, spatial width $\sigma_x$, analysis angles $\{\alpha_q\}_{q=1}^{B}$, and search grids $\mathcal{G}_{\alpha}$, $\mathcal{G}_r$, and $\mathcal{G}_{\theta}$.
\ENSURE Estimated UE location $(\hat{r},\hat{\theta})$.
\FOR{$k=1,\ldots,K_s$}
    \STATE Obtain $\boldsymbol{W}_k$ using \eqref{eq:wavelet_matrix}.
    \STATE Obtain the whitening matrix $\boldsymbol{Q}_k$ using \eqref{eq:cholesky_decomposition} and \eqref{eq:whitening_matrix}.
    \STATE Compute $\boldsymbol{Y}_k^{\mathrm{w}}=\boldsymbol{Q}_k\boldsymbol{W}_k\boldsymbol{Y}$ and $\boldsymbol{R}_k^{\mathrm{w}}$ using \eqref{eq:wavelet_covariance}.
    \STATE Obtain $\boldsymbol{E}_{n,k}^{\mathrm{w}}$ from the eigenvectors of $\boldsymbol{R}_k^{\mathrm{w}}$ corresponding to the $B-1$ smallest eigenvalues.
    \STATE Compute $\boldsymbol{b}_k(\alpha)$ using \eqref{eq:wavelet_effective_steering}.
    \STATE Compute and normalize $P_k^{\mathrm{w}}(\alpha)$ over $\mathcal{G}_{\alpha}$ using \eqref{eq:wavelet_music_spectrum} and \eqref{eq:normalized_local_spectrum}.
\ENDFOR
\STATE Calculate $\alpha_k(r,\theta)$ for all $k$ over $\mathcal{G}_r\times\mathcal{G}_{\theta}$ using \eqref{eq:jiaodu}.
\STATE Compute $J(r,\theta)$ from the normalized wavelet-domain spectra using \eqref{eq:2d_fused_spectrum}, and find its maximum to estimate $(\hat{r},\hat{\theta})$.
\end{algorithmic}
\end{algorithm}

\section{Complexity Analysis}
\label{subsec:complexity}
Table~\ref{tab:complexity_comparison} summarizes the dominant computational complexities of full-array 2D-MUSIC and the proposed OSP and WSP algorithms. For a unified representation, let $G_r=|\mathcal{G}_r|$, $G_\theta=|\mathcal{G}_\theta|$, and $G_\alpha=|\mathcal{G}_\alpha|$ denote the numbers of grid points in the distance, global-angle, and local-angle search grids, respectively. The parameters $M$, $T$, $K_s$, $L_0$, $\Delta$, and $B$ retain the definitions given in the preceding sections. The following analysis focuses on the dominant computational costs of received-data processing, covariance matrix construction, EVD, and spectrum evaluation, and expresses the resulting complexities using $\mathcal{O}$ notation.

\begin{table}[!t] 
\caption{Computational Complexity Comparison} 
\label{tab:complexity_comparison} 
\centering 
\renewcommand{\arraystretch}{1.1} 
\setlength{\tabcolsep}{3.5pt} 
\footnotesize 
\begin{tabular}{c|c} 
\hline 
Algorithms & Dominant computational complexity \\ 
\hline 

OSP & 
\begin{tabular}{@{}c@{}} 
$\mathcal{O}\!\left( 
K_s\left[
(T+G_\alpha)(L_0+2\Delta)^2
\right.\right.$ \\ 
$\left.\left.
+(L_0+2\Delta)^3
+G_rG_\theta
\right]
\right)$ 
\end{tabular} 
\\ 
\hline 

WSP & 
\begin{tabular}{@{}c@{}} 
$\mathcal{O}\!\left( 
K_s\left[
TMB
+(T+G_\alpha)B^2
\right.\right.$ \\ 
$\left.\left.
+B^3
+G_rG_\theta
\right]
\right)$ 
\end{tabular} 
\\ 
\hline 

2D-MUSIC & 
\begin{tabular}{@{}c@{}} 
$\mathcal{O}\!\left( 
M^2T 
+ M^3 
+ G_rG_\theta M^2 
\right)$ 
\end{tabular} 
\\ 
\hline 

\end{tabular} 
\end{table}

For the OSP algorithm, the $k$-th overlapping subarray contains $L_k$ elements, while each interior subarray contains $L_0+2\Delta$ elements. To characterize the dominant computational cost, $L_0+2\Delta$ is adopted as the representative dimension for local processing. For $T$ snapshots, constructing the sample covariance matrices of the $K_s$ local subarrays requires $\mathcal{O}\!\left(K_sT(L_0+2\Delta)^2\right)$ operations, while performing the corresponding EVDs requires $\mathcal{O}\!\left(K_s(L_0+2\Delta)^3\right)$ operations. The 1D local MUSIC spectra are then evaluated over $G_\alpha$ local-angle grid points for each subarray, resulting in a complexity of $\mathcal{O}\!\left(K_sG_\alpha(L_0+2\Delta)^2\right)$. During distance--angle spectrum fusion, each candidate distance--angle pair requires only the calculation of the $K_s$ corresponding local angles and the combination of their local spectral values, leading to a complexity of $\mathcal{O}\!\left(G_rG_\theta K_s\right)$.

For the WSP algorithm, the full-array received data are spatially transformed at the $k$-th local center using the wavelet transform matrix $\boldsymbol{W}_k\in\mathbb{C}^{B\times M}$. For $T$ snapshots and $K_s$ local centers, this operation has a computational complexity of $\mathcal{O}\!\left(K_sTMB\right)$. The resulting wavelet-domain observations are subsequently whitened, and the corresponding sample covariance matrices are constructed. Both operations are performed in a $B$-dimensional space, resulting in a dominant computational complexity of $\mathcal{O}\!\left(K_sTB^2\right)$. Performing the EVDs of the $B\times B$ sample covariance matrices for all local centers requires $\mathcal{O}\!\left(K_sB^3\right)$ operations. Evaluating the 1D wavelet-domain MUSIC spectra over a local angular search grid containing $G_\alpha$ search points incurs a computational complexity of $\mathcal{O}\!\left(K_sG_\alpha B^2\right)$. As in the OSP algorithm, the distance--angle spectrum fusion only requires calculating the corresponding local angles for each candidate distance--angle location and combining the associated local spectral values. Therefore, this step has a computational complexity of $\mathcal{O}\!\left(G_rG_\theta K_s\right)$. Note that the wavelet transform matrix $\boldsymbol{W}_k$ and the whitening matrix $\boldsymbol{Q}_k$ depend only on the predefined array geometry, wavelet parameters, and local-center locations and can be precomputed. Hence, the costs of constructing these matrices are excluded from the computational complexity.

For $M=128$, $T=200$, $G_r=201$, $G_\theta=301$, and $G_\alpha=8001$,
the estimated total computational complexities of the OSP and WSP algorithms are $3.85\%$ and $3.39\%$ of the full-array 2D-MUSIC, respectively. Most of the reduction comes from the 2D search. At each distance--angle point, combining eight local MUSIC spectrum values has about $1/2048$ of the computational complexity of evaluating the full-array spectrum. The smaller covariance matrices also reduce the estimated EVD computational complexities of the OSP and WSP algorithms to about $1/19$ and $1/28$ of the full-array EVD complexity, respectively.

\section{Numerical Results}
\label{sec:numerical_results}
In this section, we evaluate the localization accuracy of the proposed OSP and WSP algorithms through numerical simulations. Unless otherwise specified, the receiver employs a ULA with $M=128$ antenna elements and half-wavelength spacing, i.e., $d=\lambda/2$. The default carrier frequency is $f_c=30$~GHz, corresponding to $\lambda=0.01$~m. The UE is located at $(r,\theta)=(30\,\mathrm{m},15^\circ)$, where the angle is measured with respect to the array normal, i.e., the positive $y$-axis. The received snapshots are generated according to the near-field spherical-wave signal model in \eqref{eq:full_array_data}. The default number of snapshots is $T=200$, and all reported localization-error results are averaged over $N_{\mathrm{MC}}=500$ independent Monte Carlo trials. The signal-to-noise ratio (SNR), number of snapshots, and carrier frequency are varied over $\{-10,-5,0,5,10\}$~dB, $\{50,150,250,350,450,550\}$, and $\{30,40,50,60,70\}$~GHz, respectively. In the frequency sweep, the array aperture is fixed at $D=0.635$~m, while the number of antenna elements increases with the carrier frequency.

The proposed OSP and WSP algorithms are compared with 2D-MUSIC, a non-overlapping subarray algorithm, and polar-domain simultaneous orthogonal matching pursuit (P-SOMP). The 2D-MUSIC algorithm uses the full-array near-field steering vector to perform a 2D distance--angle search. The non-overlapping subarray algorithm follows the same local spectral fusion principle as the OSP algorithm but does not use overlapping aperture expansion, thereby isolating the effect of subarray overlap. The P-SOMP algorithm is a polar-domain sparse recovery algorithm for localization. The Cram\'er--Rao bound (CRB) is included as a theoretical reference for localization accuracy.

The localization accuracy of all algorithms is evaluated using the localization root-mean-square error (RMSE), defined as
\begin{equation}
    \mathrm{RMSE}
    =
    \sqrt{
    \frac{1}{N_{\mathrm{MC}}}
    \sum_{i=1}^{N_{\mathrm{MC}}}
    \left\|
    \hat{\boldsymbol{p}}_{\mathrm{UE}}^{(i)}
    -
    \boldsymbol{p}_{\mathrm{UE}}
    \right\|_2^2
    },
    \label{eq:rmse_position}
\end{equation}
where $\boldsymbol{p}_{\mathrm{UE}}=[r\sin\theta,\,r\cos\theta]^{\mathrm{T}}$ is the real UE location, and $\hat{\boldsymbol{p}}_{\mathrm{UE}}^{(i)}=[\hat r^{(i)}\sin\hat\theta^{(i)},\hat r^{(i)}\cos\hat\theta^{(i)}]^{\mathrm T}$ is the estimated UE location obtained from the estimated distance--angle pair $(\hat r^{(i)},\,\hat\theta^{(i)})$ in the $i$-th Monte Carlo trial.

\subsection{Characteristics of the Distance--Angle Spectrum}
\label{fifth-1}
We examine the distance--angle spectra produced by the WSP algorithm for a single near-field UE, two near-field UEs, and a mixed scenario with one near-field UE and one far-field UE. The near-field and far-field array responses are modeled using spherical and plane waves, respectively.

\begin{figure}[!t]
    \centering
    \includegraphics[width=0.95\columnwidth]{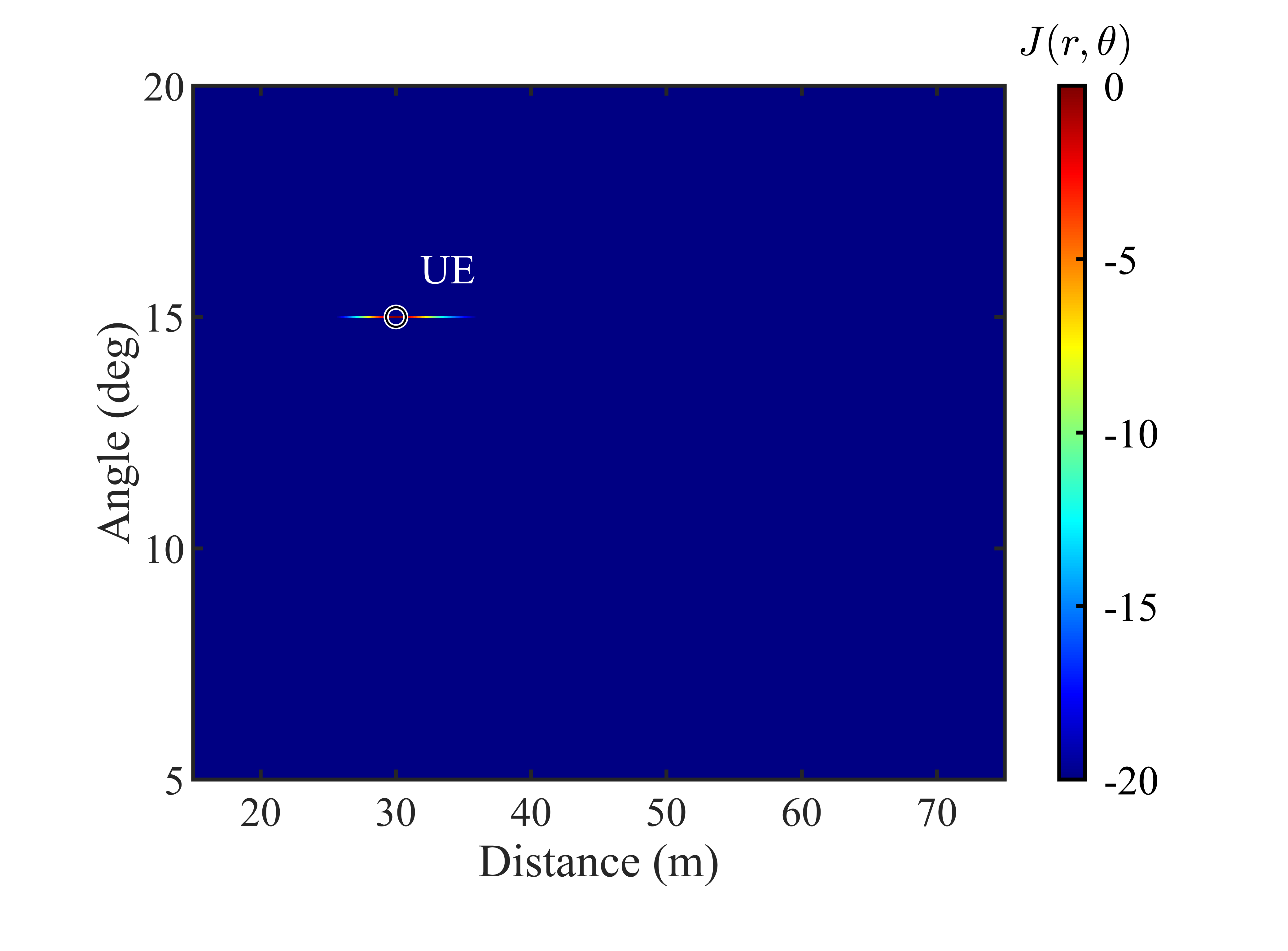}
    \caption{WSP distance--angle spectrum for one near-field UE.}
    \label{fig:single}
\end{figure}
\begin{figure}[!t]
    \centering
    \includegraphics[width=0.95\columnwidth]{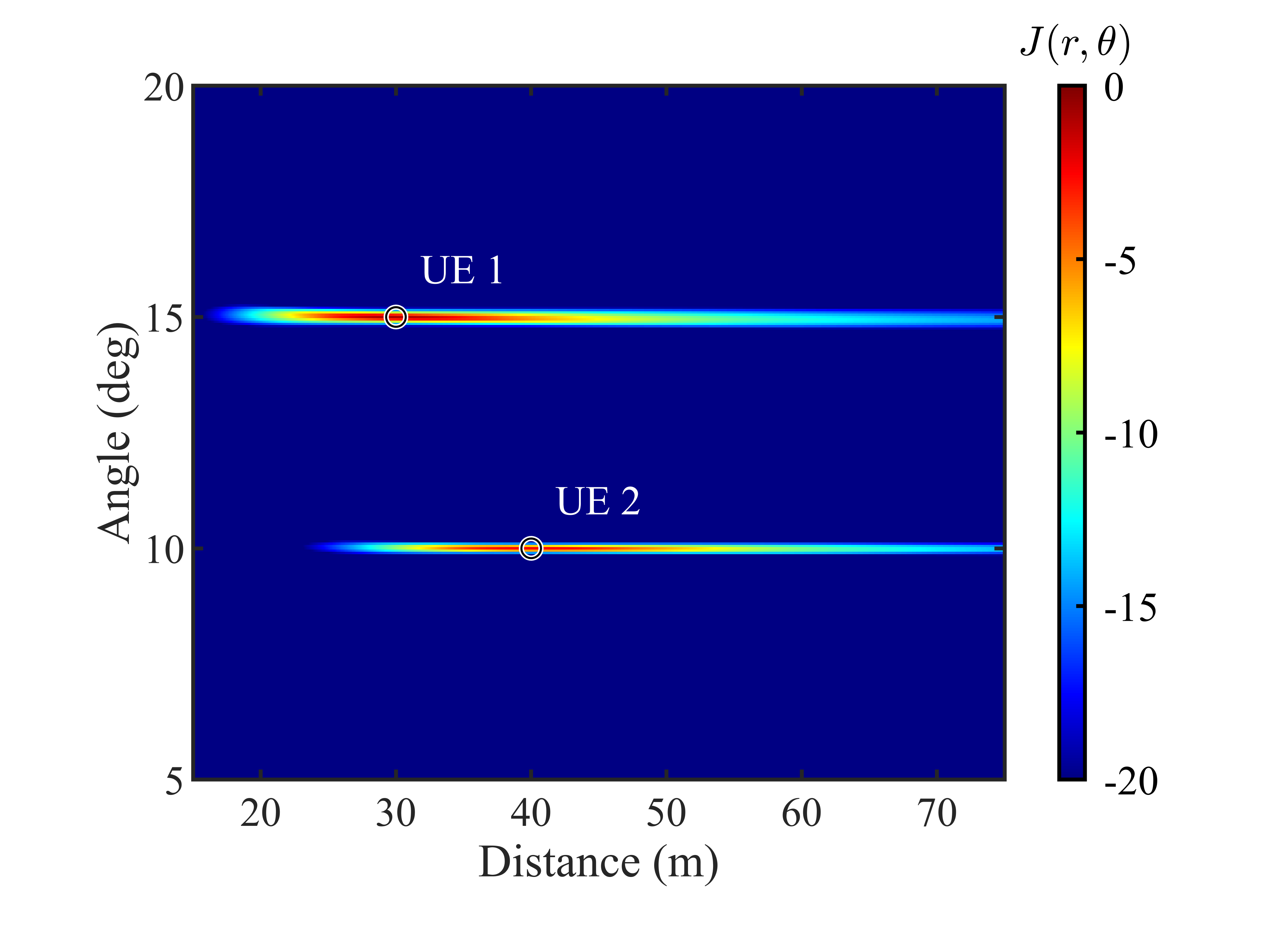}
    \caption{WSP distance--angle spectrum for two near-field UEs.}
    \label{fig:double}
\end{figure}

\begin{figure}[!t]
    \centering
    \includegraphics[width=0.95\columnwidth]{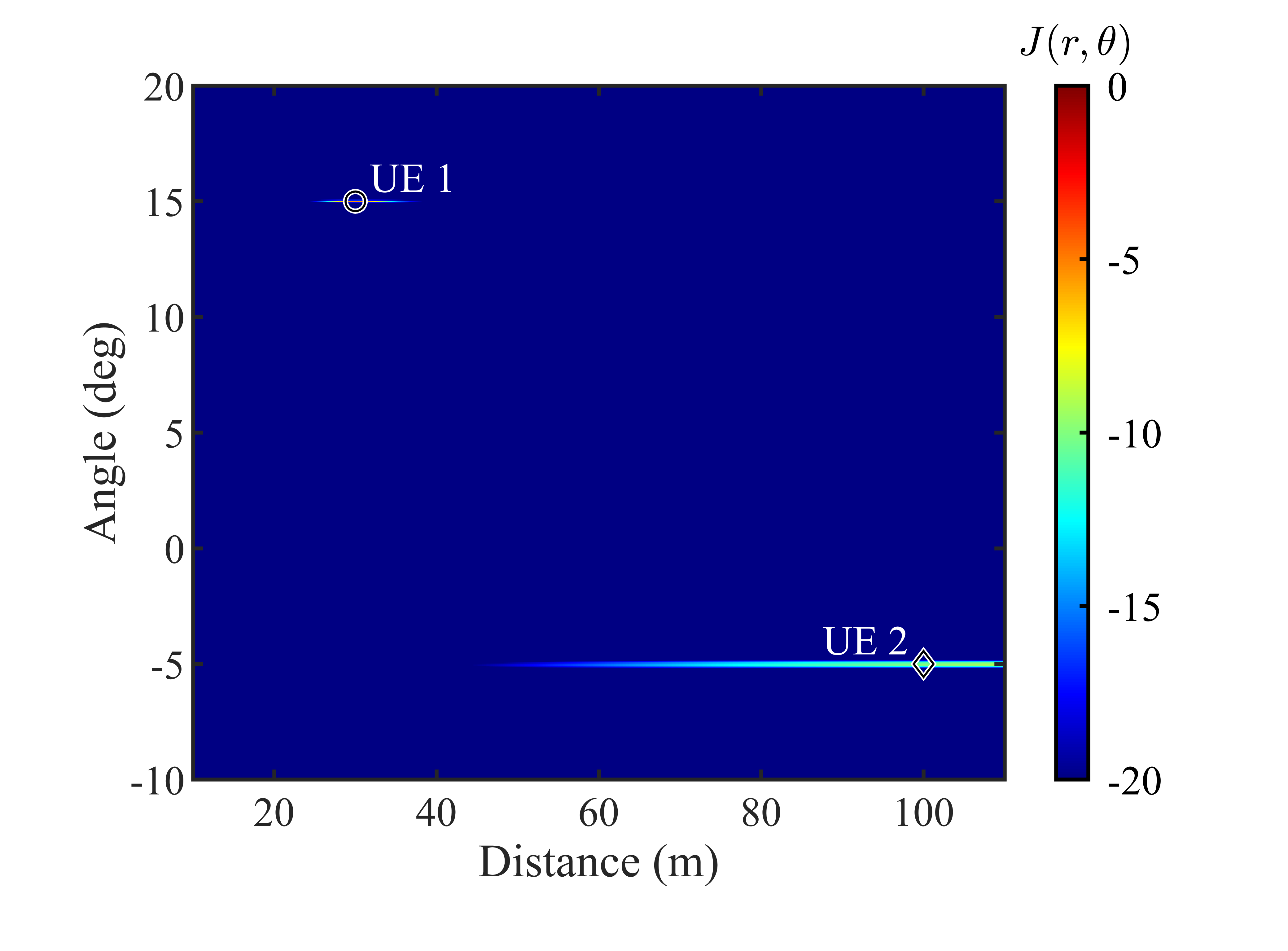}
    \caption{WSP distance--angle spectrum for one near-field and one far-field UE.}
    \label{fig:mixed}
\end{figure}
Fig.~\ref{fig:single} shows the distance--angle spectrum obtained using the WSP algorithm for a single near-field UE located at $(30\,\mathrm{m},15^\circ)$. The dominant peak occurs at the real UE location and is localized in both distance and angle, rather than forming a spectral ridge extending along either dimension. This feature indicates that spectrum fusion preserves both distance and angle information, allowing the 2D spectral peak to correspond to a unique distance--angle pair.

Fig.~\ref{fig:double} shows the distance--angle spectrum obtained using the WSP algorithm for two near-field UEs located at $(30\,\mathrm{m},15^\circ)$ and $(40\,\mathrm{m},10^\circ)$, respectively. The two UEs produce distinguishable local peaks in the distance--angle plane, with each peak corresponding to the real location of the respective UE. The proposed WSP algorithm fuses the spectra from different local centers on a common distance--angle grid, producing a distinct peak for each UE.

Fig.~\ref{fig:mixed} shows the distance--angle spectrum obtained using the WSP algorithm for a near-field UE at $(30\,\mathrm{m},15^\circ)$ and a far-field UE with a reference location of $(100\,\mathrm{m},-5^\circ)$. Unlike the two local spectral peaks observed for two near-field UEs, the mixed scenario exhibits a peak--ridge structure: the near-field UE produces a concentrated peak near its real location, whereas the far-field component extends along the distance dimension near $-5^\circ$. This difference arises because near-field spherical wavefront curvature carries distance information, whereas the phase differences across the array for a far-field plane wave depend primarily on the angle of incidence. The distance--angle spectrum preserves the distance--angle focusing characteristics of the near-field UE while displaying the angular response of the far-field component.

\subsection{Localization Performance}
\label{subsec:position_rmse_performance}
The algorithms are compared in terms of single-UE localization RMSE at different received SNRs, snapshot counts, and carrier frequencies. The OSP and WSP parameter settings are listed in Table~\ref{tab:simulation_parameters}. The number of base subarrays in OSP is selected based on preliminary parameter tests.

\begin{figure}[!t]
    \centering
    \includegraphics[width=0.95\columnwidth]{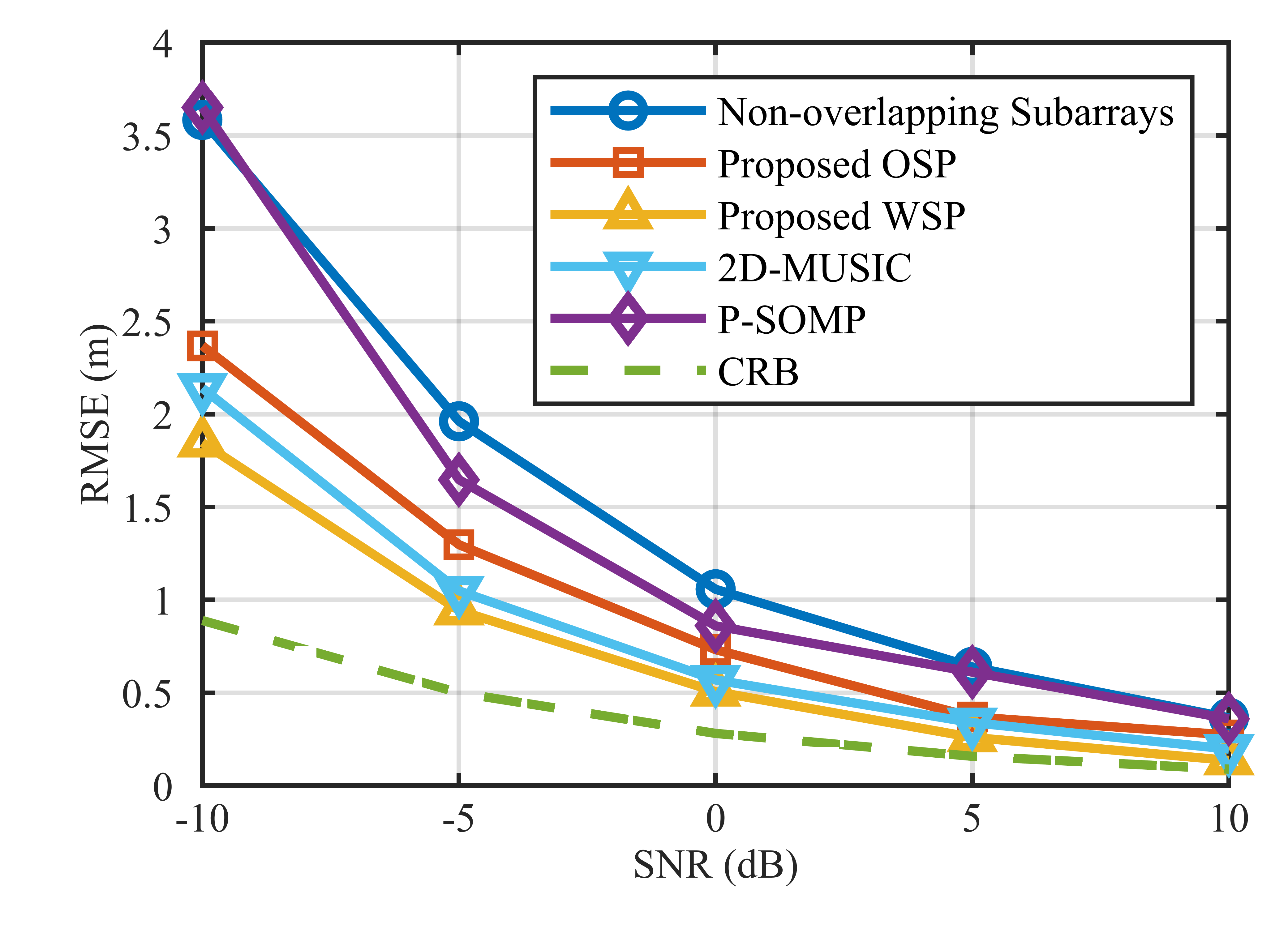}
    \caption{Localization RMSE versus SNR.}
    \label{fig:rmse_snr}
\end{figure}

Fig.~\ref{fig:rmse_snr} shows the single-UE localization RMSE of different algorithms versus the received SNR. The OSP algorithm achieves a lower RMSE than the non-overlapping subarray algorithm throughout the tested range. This observation is consistent with the increase in effective local subarray aperture provided by overlapping extension: a larger local aperture helps improve angle estimation, thereby enhancing UE localization accuracy. Further comparison shows that the WSP algorithm achieves a lower RMSE than the OSP algorithm, 2D-MUSIC, and P-SOMP at every tested SNR. By using wavelet analysis to extract local angle information at different locations along the array and fusing this information for UE localization, the WSP algorithm achieves lower localization errors under the noise levels examined.

\begin{figure}[!t]
    \centering
    \includegraphics[width=0.95\columnwidth]{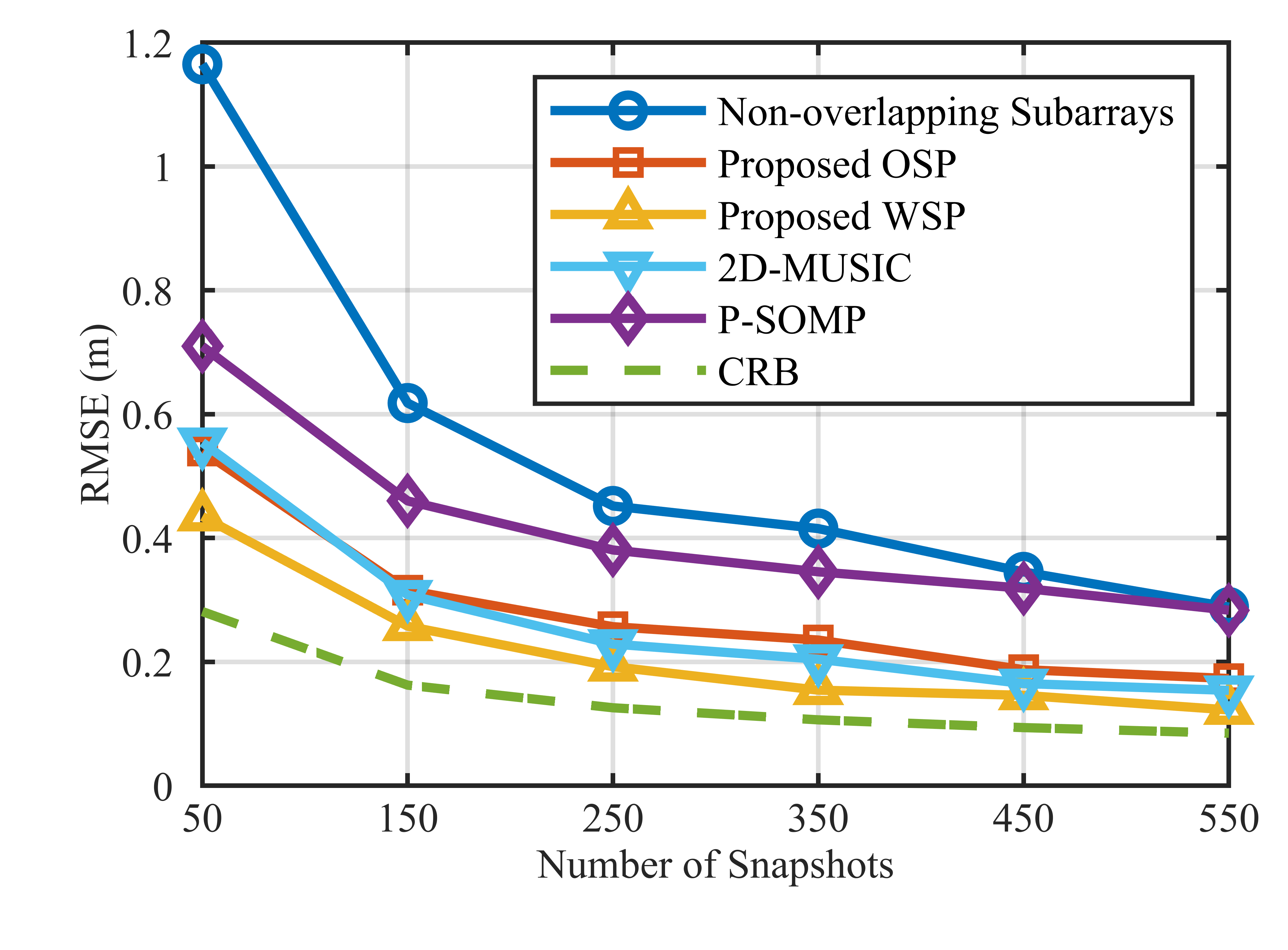}
    \caption{Localization RMSE versus the number of snapshots.}
    \label{fig:rmse_snapshots}
\end{figure}

Fig.~\ref{fig:rmse_snapshots} shows the single-UE localization RMSE of different algorithms versus the number of snapshots. As the number of snapshots increases, the localization errors of all algorithms gradually decrease. For the MUSIC-based algorithms, additional snapshots improve the accuracy of sample covariance estimation. The OSP algorithm outperforms the non-overlapping subarray algorithm throughout the tested range and achieves localization accuracy close to that of 2D-MUSIC, indicating that overlapping extension provides localization gains across different snapshot counts. The WSP algorithm consistently achieves the lowest RMSE and maintains its accuracy advantage even when few snapshots are available.
\begin{table}[!t]
\caption{Algorithm Parameters}
\label{tab:simulation_parameters}
\centering
\footnotesize
\setlength{\tabcolsep}{4pt}
\begin{tabular}{|c|c|c|c|}
\hline
\textbf{Parameter} & \textbf{Value} & \textbf{Parameter} & \textbf{Value} \\
\hline
$K_s$ & $8$ & $\sigma_x$ & $0.04$ \\
\hline
$L_0$ & $16$ & $B$ & $21$ \\
\hline
$\Delta$ & $4$ & $\rho$ & $1/3$ \\
\hline
\end{tabular}
\end{table}
\begin{figure}[!t]
    \centering
    \includegraphics[width=0.95\columnwidth]{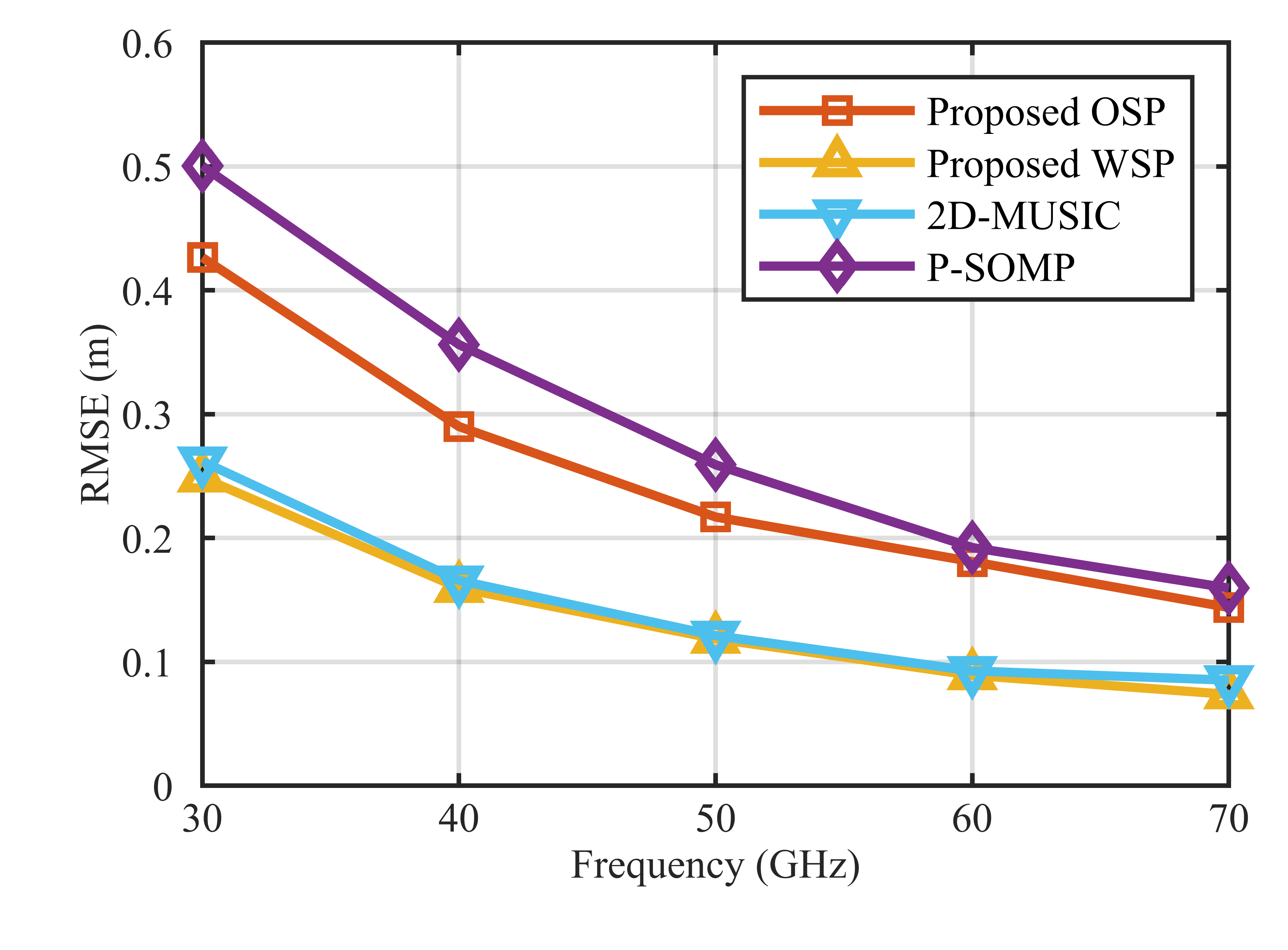}
    \caption{Localization RMSE versus carrier frequency.}
    \label{fig:rmse_frequency}
\end{figure}

Fig.~\ref{fig:rmse_frequency} shows the single-UE localization RMSE of different algorithms versus the carrier frequency. With a fixed array aperture, increasing the carrier frequency reduces the wavelength, making the array response more sensitive to changes in UE distance. Meanwhile, the increased number of antenna elements provides denser spatial sampling. As a result, the localization RMSE of all algorithms decreases with increasing carrier frequency. The OSP algorithm achieves a lower RMSE than P-SOMP but a higher RMSE than full-array 2D-MUSIC throughout the tested frequency range. The WSP algorithm achieves the lowest RMSE at all tested frequencies, with a slight accuracy advantage over 2D-MUSIC. These results indicate that extracting and fusing local angle information at different locations along the array enables the proposed WSP algorithm to achieve high localization accuracy over a wide range of carrier frequencies.

\section{Conclusion}
\label{sec:conclusion}
In this paper, we investigated near-field localization using large-aperture arrays in the mmWave band.
First, the proposed OSP algorithm expands local subarray apertures and fuses local MUSIC spectra through geometric relationships to jointly estimate distance and angle.
We analyzed the model mismatch error introduced by the local plane-wave approximation to characterize the tradeoff between aperture expansion and approximation accuracy.
Second, based on this approach, the proposed WSP algorithm employs wavelet-inspired spatial analysis functions to extend hard subarray partitioning to soft spatial weighting and incorporates noise whitening into local spectrum estimation.
Finally, numerical results show that the proposed OSP algorithm improves localization accuracy over the non-overlapping subarray algorithm.
The proposed WSP algorithm achieves the lowest localization RMSE among the algorithms tested.
Both proposed algorithms also have lower computational complexity than the  2D-MUSIC algorithm.
\bibliographystyle{IEEEtran}
\bibliography{refs}
\newpage
\vfill
\end{document}